\documentclass[lettersize,journal]{IEEEtran}
\usepackage[T1]{fontenc}
\usepackage{amsmath,amsfonts}
\usepackage{algorithm}
\usepackage{array}
\usepackage{textcomp}
\usepackage{stfloats}
\usepackage{url}
\newtheorem{assumption}{Assumption}

\usepackage{verbatim}
\usepackage{graphicx}
\usepackage{subcaption}
\usepackage{cite}
\usepackage{xcolor}
\usepackage{colortbl}
\usepackage{booktabs}
\usepackage{graphicx}    
\usepackage{subcaption}  
\usepackage{multirow}
\usepackage{algorithm}
\usepackage{algpseudocode}

\newtheorem{proposition}{Proposition}
\newcommand{\sysname }{{SIFT}}
\begin{document}

\title{SIFT: Spatio-Temporal Poisoning Defense for Heterogeneous Federated Learning}

\author{
Jingchun Zhang,
Zhuoran Ma,
Yang Wei,
Yilong Yang,
Peilin Han, 
Zhiquan Liu and
Zhuo Ma
\thanks{
Jingchun Zhang, Zhuoran Ma, Yilong Yang, Peilin Han and Zhuo Ma
are with Xidian University, Xi'an, Shaanxi, China.
}
\thanks{
Yang Wei is with Chongqing University of Posts and Telecommunications,
Chongqing, China.
}
\thanks{
Zhiquan Liu is with Jinan University, Guangzhou, China.
}
}

\maketitle

\begin{abstract}
Currently, extensive efforts have been made to defend against poisoning attacks in Federated Learning (FL). 
However, most existing defenses fall short in a more general and practical scenario, i.e., Non-IID FL. 
The core problem of current defenses lies in the fact that they are inherently incapable of distinguishing the natural drift induced by heterogeneous data distributions from the adversarial perturbations deliberately crafted by attackers. 
To address this, we propose \sysname, a novel defense framework tailored to Non-IID poisoning attacks from a two-perspective consideration. 
First, we empirically observe that in contrast to traditional distance or angular metrics, the Wasserstein distance amplifies the disparity between the natural bias introduced by Non-IID data and adversarial perturbations. 
Therefore, we propose a Wasserstein distance-based distributional alignment strategy to quantify subtle, layer-wise gradient deviations, enabling the identification of malicious perturbations that may be obscured within normal client variability. 
Second, despite the data heterogeneity of Non-IID FL, the gradient evolution trajectory of benign clients tends to follow a consistent direction over time, whereas malicious clients continue to generate gradients that deviate from the expected trajectory as much as possible to reduce the performance of the global model, leading to relative randomness of gradients. 
Leveraging this insight, {\sysname} designs an adaptive discriminative gap amplification mechanism, which dynamically calibrates per-client detection thresholds by tracking long-term behavioral biases.
Extensive experiments on standard FL benchmarks evaluate the effectiveness of {\sysname}. 
Specifically, under Non-IID settings, {\sysname} achieves an average TPR of 96.24\% and an average FPR of 2.37\%, significantly outperforming state-of-the-art defenses.
\end{abstract}

\begin{IEEEkeywords}
Federated learning, Poisoning attack, Non-IID, Defense strategy
\end{IEEEkeywords}

\section{Introduction}


\IEEEPARstart{F}{ederated} Learning (FL)~\cite{pei2024review} has emerged as a promising paradigm for distributed machine learning, enabling multiple clients to collaboratively train a global model without exposing their local data.
In a typical FL system, clients perform local training and upload their model updates to a cloud server, which aggregates these updates to construct the global model.
However, in real-world deployments, client data is inherently Non-Independent and Identically Distributed (Non-IID) due to heterogeneous user behaviors, sensing environments, and task-specific data generation~\cite{lu2024federated, mo2025ghpfl, zeng2023hfedms}.
While such heterogeneity challenges optimization~\cite{su2025joint, hu2026fast}, it also fundamentally reshapes the security landscape of FL, particularly under model poisoning attacks.


\textbf{Key Observation.} \textit{From the attacker's perspective}, Non-IID heterogeneity offers a natural camouflage.
Malicious clients can exploit the inherent variability in client updates to perform slow-drift or distribution-mimicking attacks, in which poisoned updates closely imitate the update patterns of honest clients~\cite{liu2024beyond, 9835228}.
By gradually deviating from historical update patterns or imitating the distributions of honest clients, attackers may evade conventional outlier detection, allowing malicious updates to corrupt the global model during cloud server aggregation~\cite{liu2024beyond, 9835228}.
More advanced threats include adaptive poisoning attacks~\cite{fang2020local} and Sybil attacks~\cite{werthenbach2023towards}, where adversaries may strategically manipulate or coordinate their submitted updates to evade detection, further challenging existing defenses.

\textit{From the defender's perspective}, the core difficulty lies in the \emph{indistinguishability} between benign heterogeneity and adversarial manipulation. 
As clients retain their raw training data locally, the cloud server primarily relies on the uploaded model updates to detect potential poisoning attacks.
Existing defenses largely rely on point-wise metrics or static statistical assumptions, which break down under Non-IID settings. 
1) Defenses relying on Euclidean distance or gradient norms, such as RFA~\cite{pillutla2022robust} and Norm Clipping~\cite{mcmahan2017communication}, can effectively mitigate large-norm poisoning attacks.
But in Non-IID FL, data heterogeneity induces benign but large gradient norms among honest clients, causing a sharp rise in false positives of the defense, leading to erroneously eliminate directions corresponding to rare classes and ultimately causing global model drift. 
2) For Direction-based defenses like FoolsGold~\cite{fung2020limitations} and FLTrust~\cite{cao2020fltrust} that exhibit high sensitivity to large-angle poisoning attacks, enabling high-recall detection of malicious gradients on the cosine hypersphere. 
However, Non-IID heterogeneity induces intrinsic dispersion among benign gradient orientations, yielding a cosine-similarity distribution that significantly overlaps with malicious updates and resulting in a sharp increase in false positives. 
Moreover, a static reference direction, e.g. the previous global gradient, is biased under Non-IID conditions, rendering the angular threshold incapable of self-adaptation and causing the defense to degenerate as training drifts.
3) The methods relying on model update consistency and assume a constant distribution of client data, e.g. FLDetector~\cite{10.1145/3534678.3539231} and FedRecover~\cite{cao2023fedrecover}, also face the challenge of static reference indicators being prone to failure due to drift with the training distribution and difficulty in setting thresholds under Non-IID. 

To address this challenge, we revisit the fundamental question: \textit{what distinguishes adversarial gradients from benign ones under Non-IID FL?} 
We argue that the key lies beyond instantaneous observations of gradients. 
While benign updates share a common optimization objective, they exhibit \textit{structural consistency} in the gradient space and \textit{temporal consistency} across training rounds. 
In contrast, adversarial perturbations inevitably disrupt one or both of these properties, even when carefully designed to remain stealthy.

Motivated by this insight, we propose {\sysname}, a spatio-temporal modeling framework that jointly captures the \textit{distributional structure} and \textit{evolution dynamics} of client gradients. 
From a spatial perspective, we model gradients as distributions and leverage Wasserstein distance to measure their structural alignment with a global prototype, enabling geometry-aware detection of anomalous updates. 
From a temporal perspective, we track the evolution of client behaviors and identify persistent deviations from expected optimization trajectories. With the spatio-temporal modeling, {\sysname} effectively distinguishes adversarial perturbations from natural heterogeneity.
The main contributions are summarized as follows:
\begin{itemize}
    \item \textbf{Wasserstein Distance-based Information Alignment:} To capture subtle, layer-wise behavior information difference, {\sysname} employs a Wasserstein distance metric to measure the alignment of optimization information across updated gradients and effectively distinguish malicious gradients from natural bias gradients even when malicious gradients are camouflaged within natural variability.
    \item \textbf{Adaptive Behavior Consistency Discrimination}: Addressing the issue of static references being prone to drift and the difficulty of setting thresholds, {\sysname} designs an adaptive behavior consistency discrimination mechanism, which dynamically adjusts per-client detection thresholds based on long-term behavioral patterns.
    \item \textbf{Superior Performance in Non-IID FL.} We conducted extensive experiments on standard FL benchmarks, demonstrating that {\sysname} consistently achieves superior detection performance and robustness. Under Non-IID settings, {\sysname} attains an average TPR of 96.24\% and an average FPR of 2.37\%, significantly outperforming state-of-the-art methods. 
\end{itemize} 

\section{Related Work}

\subsection{Model Poisoning Attacks in FL}

Model poisoning attacks in FL can be categorized as \textit{adaptive} and \textit{non-adaptive} poisoning attacks~\cite{cryptoeprint:2025/510, sokflpoison}. 
These attacks aim to subvert model aggregation by injecting malicious gradients, thereby disrupting model convergence or reducing overall performance. 

\textit{Adaptive attacks} dynamically adjust their malicious updates according to the training state or defense mechanisms, making them particularly difficult to detect. 
Fang et al.~\cite{fang2020local} formulated distinct optimization objectives tailored to bypass specific robust aggregators, such as Krum~\cite{blanchard2017machine} and Trimmed-Mean~\cite{yin2018byzantine}, to generate adversarial gradients. 
Building on this idea, Min-Max and Min-Sum attacks~\cite{shejwalkar2021manipulating} constrain adversarial updates within the acceptance region of defense mechanisms by minimizing Euclidean distances to benign gradients, thus achieving stealthy yet effective manipulation. 
Moreover, in black-box settings, AMA~\cite{11108303} locally generates adversarial perturbations via gradient-based optimization, enabling adaptive attack construction without requiring knowledge of other clients or the aggregation rule.
More recently, DamPa~\cite{hu2025dampa} considers dynamic adaptive
poisoning, where malicious updates are continuously adjusted according
to the evolving training state, further increasing the difficulty of
defenses relying on static detection criteria.

\textit{Non-adaptive attacks} rely on predefined statistical features, structural patterns, or consistent attack strategies without dynamically optimizing malicious updates against the current aggregation process. 
Baruch et al.~\cite{baruch2019little} proposed the LIE attack, which leverages global mean and variance statistics to craft stealthy perturbations that systematically bias the model. 
Similarly, DMPA~\cite{11362944} coordinates multiple malicious clients to align their updates with the overall distribution, thereby masking their collective poisoning traces. FedGhost~\cite{ma2025FedGhost} mimics the momentum trajectory of benign training to evade aggregation-based detection without requiring access to real-time client updates.
Meanwhile, PoisonedFL~\cite{11093946} maintains a consistent attack
direction across multiple rounds, enabling cumulative degradation of
the global model even without knowledge of the aggregation mechanism
or peer updates.

\subsection{Defense Approaches Against Model Poisoning}

We can classify existing FL defense schemes into three primary categories based on their evaluation metrics: distance-based defenses, direction-based defenses, and consistency-based defenses~\cite{sokflpoison,10024252}. 

Distance-based defenses focus on identifying malicious gradients by quantifying the spatial proximity and magnitude divergence between local updates. 
For example, mKrum~\cite{blanchard2017machine} identifies a trusted subset by minimizing the sum of pairwise Euclidean distances to find the most central candidates. 
Similarly, FLAME~\cite{nguyen2022flame} utilizes density-based clustering to isolate and prune malicious feature clusters that deviate spatially from the majority. 
To further handle complex spatial distributions, recent approaches like FLEDGE~\cite{castillo2023fledge} integrate Kernel Density Estimation (KDE) to evaluate the relative spatial density of local updates, effectively filtering out isolated malicious gradients even in highly Non-IID environments. 
More recently, CFFL~\cite{wang2025defense} introduces a
neighborhood-based metric to alleviate the limitations of conventional
distance measurements in high-dimensional model-update spaces,
providing a more discriminative characterization of abnormal updates.

Direction-based defenses evaluate the reliability of local updates by analyzing their angular alignment with a trusted reference or the global consensus, typically utilizing cosine similarity. RDCBA-FEL~\cite{11230655} provides a multi-dimensional assessment by scrutinizing directional alignment to intercept anomalous updates. 
To establish a more reliable baseline for this directional comparison, FLTrust~\cite{cao2020fltrust} maintains a server-side root dataset to generate a benchmark gradient, subsequently assigning trust scores (e.g., via ReLU-clipped cosine similarity) to clients based on their spatial alignment with this verified reference.

Consistency-based defenses shift the focus from single-round static metrics to the dynamic, structural, or historical behavior of client updates. Spectral methods like DnC~\cite{shejwalkar2021manipulating} and BOBA~\cite{bao2024boba} project gradients onto low-dimensional subspaces to filter out updates with abnormal variance, effectively modeling the honest distribution as a simplex. Extending this to structural manifolds, FedRED~\cite{xie2024fedredefense} calculates the PCA reconstruction error of local updates to expose artificial gradient poisoning that fails to compress into the authentic data manifold. 
FLGuardian~\cite{zhou2025flguardian} performs fine-grained update
analysis, while GradCAM-AE~\cite{zheng2025gradcam} projects model
information into more discriminative representations for malicious
client detection.
Beyond structural traits, temporal consistency approaches like FLDetector predict normal updates using historical optimization trajectories, while methods like EndPCA~\cite{11358404} establish trusted auxiliary data to continuously calibrate these metrics.

\section{Threat Model}

We consider a FL system following the FedAvg protocol, consisting of a trusted central server and $N$ clients $\mathcal{C}=\{c_1,c_2,\ldots,c_N\}$.
Each client $c_i$ maintains a private local dataset $\mathcal{D}_i$ and performs local training using the global model distributed by the server.
At each communication round $t$, clients upload their local gradients $g_i^{(t)}$ to the server for global model aggregation.
We focus on Non-IID FL, where heterogeneous local data distributions naturally induce variations in gradient magnitude, direction, and temporal evolution.
The central server is responsible for detecting and filtering potentially malicious gradients before aggregation.

We focus on model poisoning attacks, where an adversary controls a subset of clients $\mathcal{M}\subset\mathcal{C}$ and manipulates their uploaded gradients to degrade global model performance.
The remaining clients $\mathcal{B}=\mathcal{C}\setminus\mathcal{M}$ are considered benign.
Following common assumptions in federated poisoning studies~\cite{nguyen2022flame,martinez2023communication,cao2023fedrecover,ma2022shieldfl}, we assume that the adversary controls fewer than half of the clients:
\begin{equation}
    |\mathcal{M}| < \frac{N}{2}.
\end{equation}
Under this benign-majority assumption, malicious clients may coordinate their updates to strengthen the poisoning effect while attempting to remain indistinguishable from benign clients.

For a compromised client, the malicious gradient at round $t$ is represented as
\begin{equation}
    g_{\mathrm{adv}}^{(t)}
    =
    g_{\mathrm{ref}}^{(t)}
    +
    \delta^{(t)},
    \label{eq:adv_grad}
\end{equation}
where $g_{\mathrm{ref}}^{(t)}$ denotes an attack-specific reference gradient and $\delta^{(t)}$ represents the adversarial perturbation.
Depending on the attack strategy, the reference gradient may be obtained from local training, estimated benign gradients, or historical global updates.
The adversary seeks to manipulate the global optimization process while minimizing the statistical discrepancy between malicious and benign gradients, thereby evading server-side detection.

We consider both adaptive and non-adaptive poisoning attacks.
The adversary has full control over the local training processes and uploaded gradients of compromised clients, but cannot modify benign clients' updates, access their private datasets, or compromise the central server.
Non-adaptive attacks construct poisoned gradients using predefined perturbation strategies, whereas adaptive attacks may exploit available training information, historical updates, or knowledge of the aggregation rule to dynamically adjust their perturbations.
Under these capabilities, {\sysname} aims to identify malicious clients by examining the spatial structural deviations and temporal behavioral inconsistencies of their uploaded gradients, without relying on a specific attack-generation mechanism.

\begin{figure}[t]  
    \centering
    \includegraphics[width=0.43\textwidth]{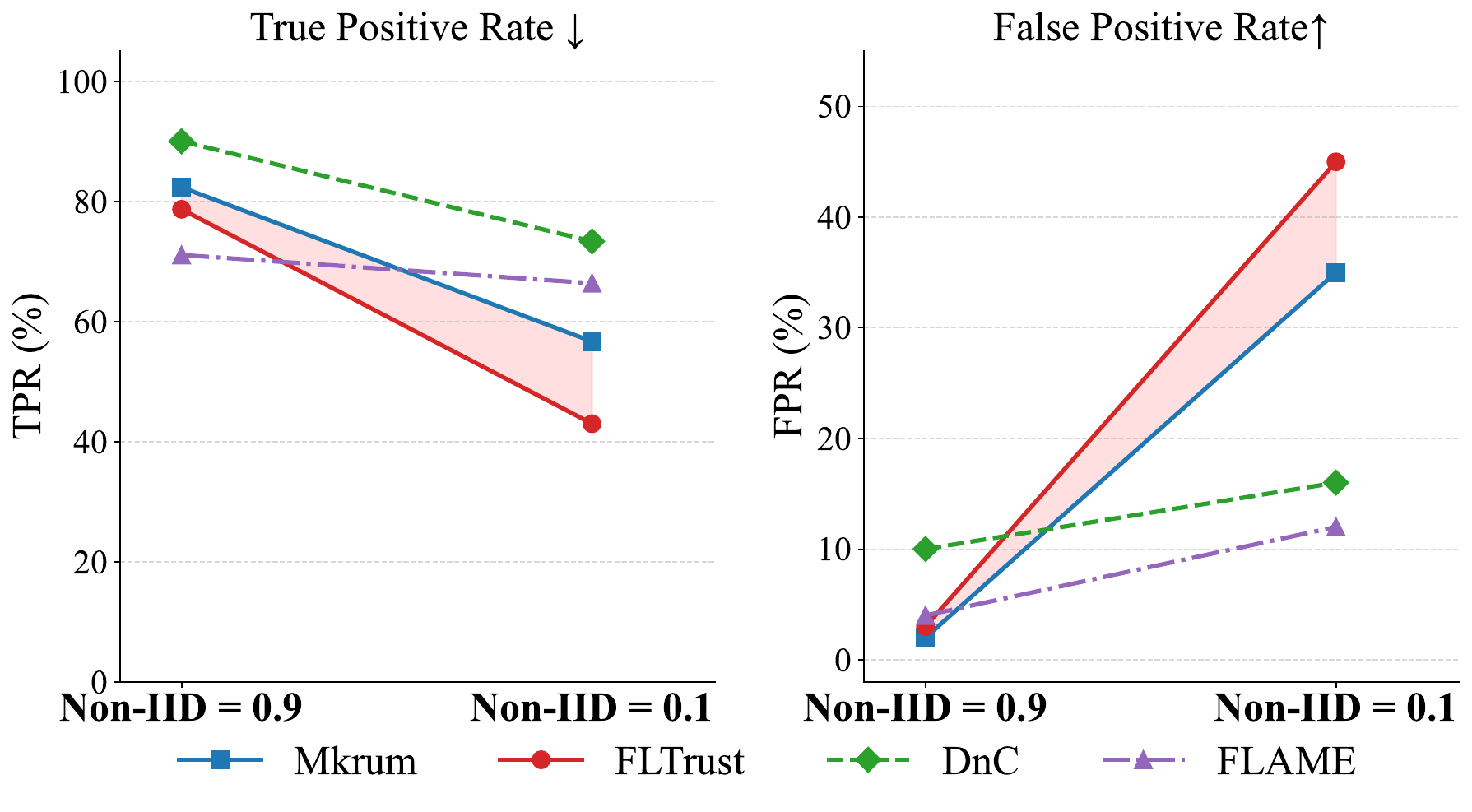}
    \caption{Performance Degradation of Existing Defenses under Highly Non-IID Conditions.}
    \label{fig:dis2}
\end{figure}

\begin{figure*}[t]  
    \centering
    \includegraphics[width=1.0\textwidth]{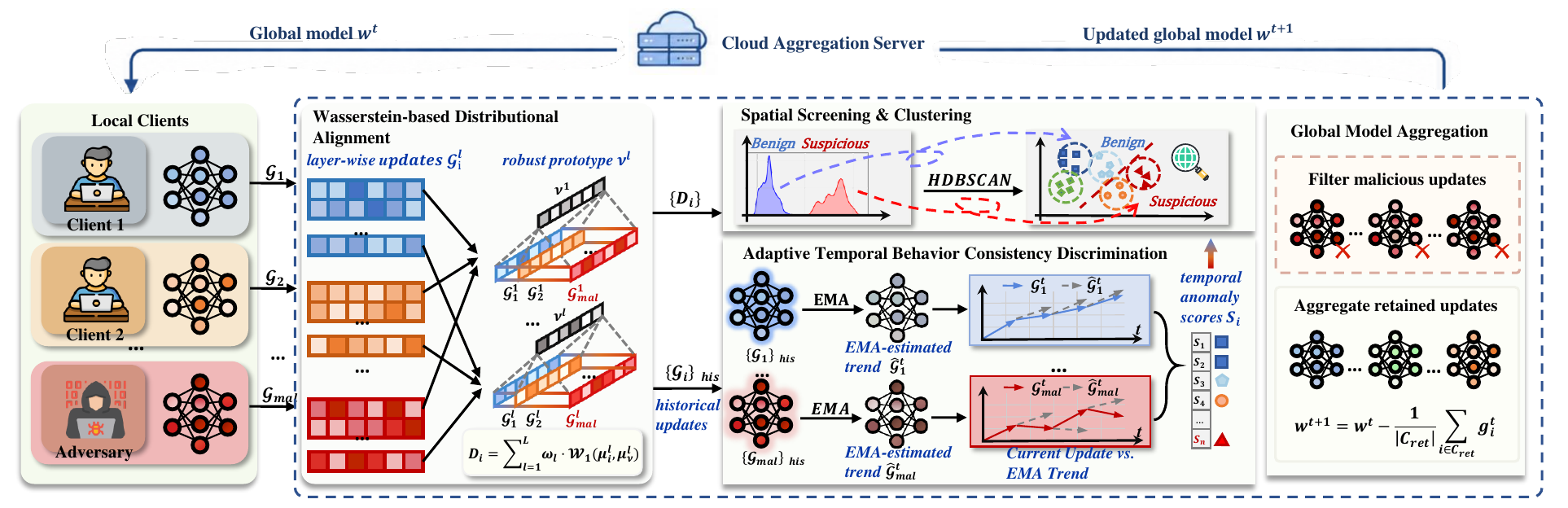}
    \captionsetup{justification=centering}
    \caption{Overview of \sysname.}
    \label{fig:framework}
\end{figure*}

\section{Methodology}

\subsection{Motivation of \sysname}

Gradient Modeling under Non-IID and Adversarial Perturbations.
To characterize local updates under heterogeneous data and poisoning attacks, we decompose each client gradient into the global gradient and two deviation terms. Let $g_{pdata}^{t}$ denote the gradient associated with the global data distribution at communication round $t$. The gradient uploaded by client $c_i$ is modeled as
\begin{equation}
    g_i^t
    =
    g_{pdata}^t
    +
    \delta_{nat,i}^t
    +
    \delta_{adv,i}^t,
    \label{eq:gradient_decomposition}
\end{equation}
where $\delta_{nat,i}^t$ denotes the natural deviation caused by local data heterogeneity, and $\delta_{adv,i}^t$ denotes the adversarial perturbation. 
For benign clients, $\delta_{adv,i}^t=0$, whereas malicious clients introduce an additional perturbation to influence the global optimization process.

Under IID data, benign gradients are generally concentrated around a common optimization direction. 
In Non-IID FL, however, differences in local data distributions can lead to substantial variations in both gradient magnitude and direction. 
As a result, the deviation induced by $\delta_{nat,i}^t$ may be comparable to that introduced by $\delta_{adv,i}^t$. 
This overlap makes it difficult to distinguish malicious updates from benign but heterogeneous updates using only single-round gradient statistics.

\paragraph{Empirical Observations}
As shown in Fig.~\ref{fig:dis2}, representative defenses based on Euclidean distance or cosine similarity~\cite{cao2020fltrust, blanchard2017machine, nguyen2022flame, shejwalkar2021manipulating} suffer clear performance degradation as data heterogeneity increases. 
The distributions of benign and malicious gradients become increasingly overlapped, which leads to lower true positive rates and higher false positive rates.

The main reason is that these metrics only measure point-wise geometric differences. 
Euclidean distance captures magnitude-level deviation, while cosine similarity measures directional inconsistency. 
However, both types of variation can naturally arise from Non-IID local data. 
Therefore, a large geometric deviation does not necessarily indicate malicious behavior. 
At the same time, adaptive attackers can constrain their perturbations to remain within the range of benign variations, further reducing the effectiveness of static decision boundaries.

\paragraph{Theoretical Insight}
Equation~\eqref{eq:gradient_decomposition} shows that the key challenge lies in separating $\delta_{nat,i}^t$ from $\delta_{adv,i}^t$. 
From the server's perspective, both appear as deviations from $g_{pdata}^t$. Since $\delta_{nat,i}^t$ can vary substantially across clients, benign and malicious gradients may occupy overlapping regions in the gradient space. 
Moreover, a strong adversary can deliberately adjust $\delta_{adv,i}^t$ to mimic the statistical characteristics of benign updates, making point-wise detection even less reliable.

These observations suggest that single-round geometric measurements are insufficient for robust poisoning detection under Non-IID settings. Although benign clients may exhibit large instantaneous deviations, their updates are still governed by the same global learning objective and thus preserve certain regularities in gradient structure and temporal evolution. 
In contrast, malicious clients introduce persistent perturbations to alter the global optimization trajectory, which can break these regularities.

Motivated by this difference, {\sysname} models client behavior from two complementary perspectives. 
First, it captures the distributional structure of gradients to identify spatial inconsistency beyond point-wise distance measurements. 
Second, it tracks the evolution of client updates across communication rounds to detect abnormal temporal behavior. 
These two properties form the basis of the spatio-temporal detection framework described in the following sections.

\subsection{Overview of {\sysname}}

To address the above challenge, {\sysname} proposes a spatio-temporal modeling framework to distinguish adversarial perturbations from natural heterogeneity-induced deviations. 
The overall framework is illustrated in Fig.~\ref{fig:framework}.

\begin{itemize}
    \item 
    \textit{From the spatial perspective}, we model client gradients in a distributional space to capture their intrinsic geometric structure. Instead of treating gradients as independent vectors, {\sysname} characterizes their global structural alignment and evaluates each update via its Wasserstein distance to a robust prototype, which reflects the dominant optimization direction. This enables robust identification of structurally inconsistent gradients that deviate from the underlying optimization pattern.

    \item 
    \textit{From the temporal perspective}, {\sysname} further models the evolution dynamics of client updates across training rounds. By tracking the consistency of gradient trajectories, we capture stable optimization trends of benign clients while identifying abnormal temporal deviations introduced by adversarial manipulation.
\end{itemize}

By jointly leveraging distribution-level structural alignment and trajectory-level behavioral consistency, {\sysname} distinguishes malicious updates from benign variations under Non-IID settings. Specifically, {\sysname} characterizes client gradients from two complementary perspectives: \textit{(i)} the spatial distributional structure of local gradients across clients and \textit{(ii)} their temporal evolution dynamics throughout FL training. 
Although benign updates may exhibit substantial variations due to data heterogeneity, their optimization behavior retains structural and temporal consistency. 
In contrast, adversarial perturbations tend to disrupt one or both of these properties, providing discriminative signals for identifying malicious updates.

\subsection{Spatio-Temporal Modeling}

\begin{assumption}[Bounded Natural Deviation]
For benign clients, the deviations induced by local data heterogeneity and stochastic optimization have bounded second moments:
\begin{equation}
    \mathbb{E}\!\left[
    \left\|\delta_{nat,i}^{t}\right\|_2^2
    \right]
    \leq \sigma_{nat}^{2},
\end{equation}
where $\sigma_{nat}^{2}$ characterizes the allowable variation of benign updates under heterogeneous local data.
\end{assumption}

This assumption does not require benign gradients to be identical or tightly concentrated around a single direction. 
Instead, it only assumes that the variations caused by legitimate local training remain statistically bounded. 
This condition allows substantial client-specific deviations under Non-IID data while excluding arbitrary perturbations unrelated to the normal optimization process.

\begin{assumption}[Consistency of Benign Optimization Behavior]
Although benign clients may optimize different local objectives due to heterogeneous data distributions, their updates contribute to the same global learning task. 
Consequently, benign updates exhibit two forms of consistency:
\begin{itemize}
    \item \textit{Spatial consistency}: local gradients preserve a common distributional structure induced by the global optimization process;
    \item \textit{Temporal consistency}: the evolution of each client's updates remains correlated with its historical optimization behavior across communication rounds.
\end{itemize}
\end{assumption}

Adversarial clients, in contrast, introduce additional perturbations to manipulate the global optimization process. 
Such perturbations may preserve certain instantaneous statistics to evade detection, but they can alter the structural relation between an update and the benign population or disrupt its consistency with historical behavior. 
This motivates modeling client updates jointly from spatial and temporal perspectives.

\textbf{Spatial Structural Consistency.}
Under Assumption 1, benign gradients may exhibit considerable coordinate-wise variations, but their updates are still generated by legitimate optimization over the same learning task. 
We therefore characterize gradients at the distribution level rather than relying solely on point-wise geometric distances. 
Specifically, {\sysname} constructs a robust prototype from the received client gradients and measures the distributional discrepancy between each local update and this prototype using the Wasserstein distance.

The Wasserstein metric characterizes the amount of distributional displacement required to match two gradient representations. 
Compared with Euclidean distance or cosine similarity, it provides a distribution-level measure of structural discrepancy and is therefore less dependent on individual coordinate variations. 
Benign updates are expected to exhibit relatively consistent distributional relations to the robust prototype, whereas poisoning perturbations that alter the underlying optimization structure can introduce additional distributional discrepancies. 
The detailed construction of the gradient distributions and the corresponding Wasserstein-based score is presented in Section~\ref{sec:wasserstein_alignment}.

\textbf{Temporal Evolution Consistency.}
Spatial information alone may not be sufficient when malicious gradients are deliberately constrained to resemble benign updates in a single communication round. 
We therefore further exploit the historical evolution of client behavior. Although stochastic optimization introduces short-term fluctuations, successive updates from a benign client are generated by a correlated optimization process and thus retain temporal dependence across training rounds.

To model this temporal dependency, we maintain an exponential moving average (EMA) of the historical gradients for each client:
\begin{equation}
    \hat{\boldsymbol{h}}_i^t
    =
    \beta \hat{\boldsymbol{h}}_i^{t-1}
    +
    (1-\beta) g_i^{t-1},
    \label{eq:ema}
\end{equation}
where $\beta \in [0,1)$ controls the contribution of historical observations, and $\hat{\boldsymbol{h}}_i^t$ denotes the EMA-estimated historical optimization trend of client $c_i$. 
The deviation between $g_i^t$ and $\hat{\boldsymbol{h}}_i^t$ can then be used to quantify temporal inconsistency.

For benign clients, such deviations primarily arise from data heterogeneity and stochastic optimization and therefore remain within the range of natural behavioral variation. 
In contrast, persistent poisoning perturbations may introduce additional changes that are inconsistent with historical optimization behavior. Accordingly, spatial distributional analysis identifies structural deviations among client updates, while temporal modeling provides complementary evidence from their historical evolution. 
Their combination forms the basis of the subsequent detection procedure.

\subsection{Construction of {\sysname}}

\subsubsection{Wasserstein Distance-based Information Alignment}
\label{sec:wasserstein_alignment}

We first characterize the structural consistency of client updates in a distributional space. 
Given the gradients received from $N$ clients, we perform the analysis in a layer-wise manner to reduce the influence of scale differences across network layers. 
For the $l$-th layer, let
\begin{equation}
    \mathcal{G}^{(l)}
    =
    \left\{
    g_1^{(l)},g_2^{(l)},\ldots,g_N^{(l)}
    \right\}
\end{equation}
denote the set of local gradients. 
We construct a robust prototype
$\boldsymbol{\nu}^{(l)}$ using the coordinate-wise median:
\begin{equation}
    \boldsymbol{\nu}^{(l)}
    =
    \operatorname{Median}
    \left(
    g_1^{(l)},g_2^{(l)},\ldots,g_N^{(l)}
    \right),
    \label{eq:prototype}
\end{equation}
where the median is computed independently for each parameter coordinate. Under the benign-majority assumption, this prototype reduces the influence of a minority of manipulated updates and provides a robust reference for the dominant gradient structure.

To measure the structural discrepancy between $g_i^{(l)}$ and $\boldsymbol{\nu}^{(l)}$, we represent each layer-wise update as a discrete probability measure and employ the Wasserstein-1 distance.
For the $l$-th layer, we reshape the client update $g_i^{(l)}$ and the robust prototype $\boldsymbol{\nu}^{(l)}$ into feature matrices $X_i^{(l)},X_{\nu}^{(l)}\in\mathbb{R}^{m_l\times p_l}$, where $m_l$ denotes the size of the first tensor dimension and $p_l$ denotes the number of features in each row.
For convolutional layers, the parameter tensors are flattened along all dimensions except the first, while two-dimensional fully connected weight matrices retain their original shape.
One-dimensional parameter tensors are reshaped into feature matrices with $p_l=1$.

Let $\boldsymbol{x}_{i,k}^{(l)}$ and $\boldsymbol{x}_{\nu,k}^{(l)}$ denote the $k$-th row vectors of $X_i^{(l)}$ and $X_{\nu}^{(l)}$, respectively.
We construct uniformly weighted empirical probability measures as
\begin{equation}
    \mu_i^{(l)}
    =
    \frac{1}{m_l}
    \sum_{k=1}^{m_l}
    \delta_{\boldsymbol{x}_{i,k}^{(l)}},
    \qquad
    \mu_{\nu}^{(l)}
    =
    \frac{1}{m_l}
    \sum_{k=1}^{m_l}
    \delta_{\boldsymbol{x}_{\nu,k}^{(l)}},
\end{equation}
where $\delta_{\boldsymbol{x}}$ denotes the Dirac measure concentrated at $\boldsymbol{x}$.
Each feature vector is assigned an equal probability mass of $1/m_l$, ensuring that both measures have a total mass of one.
The distributional discrepancy is then measured as
\begin{equation}
    D_i^{(l)}
    =
    \mathcal{W}_1
    \left(
    \mu_i^{(l)},
    \mu_{\nu}^{(l)}
    \right).
    \label{eq:layer_wasserstein}
\end{equation}
Unlike point-wise geometric metrics that directly compare individual coordinates, the Wasserstein distance measures the distributional displacement between two gradient representations. 
It therefore provides a complementary description of structural variation when coordinate-level differences are enlarged by heterogeneous local data.

The layer-wise discrepancies $D_i^{(l)}$ are further combined to obtain the distributional deviation score $d_i$:
\begin{equation}
    d_i
    =
    \sum_{l=1}^{L}
    \omega_l D_i^{(l)}
    =
    \sum_{l=1}^{L}
    \omega_l
    \mathcal{W}_1
    \left(
    \mu_i^{(l)},
    \mu_{\nu}^{(l)}
    \right),
    \label{eq:distribution_score}
\end{equation}
where $\omega_l$ denotes the contribution of the $l$-th layer and
$\sum_{l=1}^{L}\omega_l=1$. 
In the default configuration, we select the last two model layers and assign equal weights to their distributional deviations, i.e., $\omega_l=0.5$ for each selected layer.
A larger $d_i$ indicates a stronger structural discrepancy between the local update and the robust reference.

Since the scale of structural deviations may vary across communication rounds, we perform population-adaptive screening according to the relative dispersion of the structural deviation scores. 
Let $\mu_d$ and $\sigma_d$ denote the mean and standard deviation of $\{d_i\}_{i=1}^{N}$ in the current round.

{\sysname} considers deviations on both sides of the current client population. 
An excessively large $d_i$ indicates a strong structural discrepancy from the robust prototype, whereas an abnormally small
$d_i$ may correspond to an over-aligned update that is unusually close to the prototype relative to the current population. 
We therefore adopt a bidirectional screening criterion and regard client $c_i$ as spatially suspicious when
\begin{equation}
    \mathcal{C}_{sus}
    =
    \left\{
    c_i \in \mathcal{C}
    \;\middle|\;
    \frac{\left|d_i-\mu_d\right|}
         {\sigma_d+\epsilon}
    > \alpha
    \right\},
    \label{eq:spatial_screening}
\end{equation}
where $\alpha$ controls the screening sensitivity and $\epsilon$ is a small constant for numerical stability. 
The remaining clients form the screened benign set
$\mathcal{C}_{ben}=\mathcal{C}\setminus\mathcal{C}_{sus}$.

\subsubsection{Adaptive Behavior Consistency Discrimination}

After spatial screening, {\sysname} further examines the temporal consistency of client updates to distinguish persistent adversarial behavior from transient variations caused by Non-IID data. 
Although benign gradients may fluctuate across communication rounds due to stochastic optimization and local data heterogeneity, successive updates from the same client generally retain temporal dependence induced by the underlying optimization process. 
In contrast, poisoning perturbations may introduce additional deviations that are inconsistent with the client's historical behavior.

To capture this temporal dependence, {\sysname} maintains an exponential moving average (EMA) for each client to estimate its recent optimization trend. For client $c_i$ at round $t$, the estimated trend is given by Eq.~\eqref{eq:ema}. 
The smoothing factor $\beta$ controls the contribution of historical information, with a larger $\beta$ placing greater emphasis on the accumulated historical trend and suppressing short-term fluctuations. Compared with directly using the previous-round gradient, EMA provides a more stable reference for evaluating the current update.

Based on the estimated trend, we define the temporal anomaly score of client $c_i$ as
\begin{equation}
    \mathcal{S}_i^t
    =
    \left\|
    g_i^t-\hat{\boldsymbol{h}}_i^t
    \right\|_2,
    \label{eq:temporal_score}
\end{equation}
which measures the deviation of the current update from its estimated historical optimization trend. 
A large $\mathcal{S}_i^t$ indicates that the current gradient is less consistent with the client's recent optimization behavior. 
However, directly applying a fixed threshold to $\mathcal{S}_i^t$ is unreliable under Non-IID settings, since benign clients with highly heterogeneous local data may also exhibit relatively large temporal deviations.

\textbf{Adaptive Tolerance Estimation.}
To account for such legitimate variations, {\sysname} derives a data-dependent tolerance boundary from the high-confidence benign set $\mathcal{C}_{ben}$ obtained during spatial screening. 
We apply HDBSCAN to $\mathcal{C}_{ben}$ to distinguish the dense benign core from the low-density fringe. 
Let $\mathcal{C}_{ben}^{out}$ denote the benign fringe, whose temporal deviations characterize the upper range of variations observed among clients that are still regarded as benign. 
The tolerance boundary at round $t$ is defined as
\begin{equation}
    \mathcal{S}_{tol}^t
    =
    \frac{1}{|\mathcal{C}_{ben}^{out}|}
    \sum_{i\in\mathcal{C}_{ben}^{out}}
    \mathcal{S}_i^t.
    \label{eq:tolerance_boundary}
\end{equation}
Rather than relying on a predefined temporal threshold, $\mathcal{S}_{tol}^t$ adapts to the current level of benign variation and therefore provides a reference for separating abnormal temporal behavior from extreme but legitimate heterogeneity.

\textbf{Cluster-level Behavior Verification.}
The suspicious set $\mathcal{C}_{sus}$ produced by spatial screening may contain both malicious clients and benign clients with large distributional deviations. 
{\sysname} therefore applies HDBSCAN to $\mathcal{C}_{sus}$ and partitions the suspicious clients into candidate groups
$\{\mathcal{G}_1,\ldots,\mathcal{G}_K\}$ according to their behavioral similarity. 
For each candidate group $\mathcal{G}_k$, we compute the mean temporal anomaly score as
\begin{equation}
    \bar{\mathcal{S}}_{\mathcal{G}_k}^t
    =
    \frac{1}{|\mathcal{G}_k|}
    \sum_{j\in\mathcal{G}_k}
    \mathcal{S}_j^t.
    \label{eq:group_temporal_score}
\end{equation}
A candidate group is identified as malicious when
\begin{equation}
    \bar{\mathcal{S}}_{\mathcal{G}_k}^t
    >
    \mathcal{S}_{tol}^t.
    \label{eq:temporal_decision}
\end{equation}

The cluster-level comparison reduces the influence of isolated fluctuations in individual temporal scores and evaluates whether a group of suspicious clients exhibits behavior beyond the variation observed in the benign reference set. 
In this way, the spatial stage identifies structurally inconsistent candidates, while temporal consistency discrimination further determines whether these deviations are supported by persistent abnormal behavior.

\subsection{Theoretical Guarantee}

We further analyze the robustness of the two key components of {\sysname}: the spatial prototype construction and the temporal behavior modeling. 
Rather than assuming an explicit separation between benign and malicious gradients, the following results characterize the conditions under which the spatial reference remains robust to malicious updates and benign temporal deviations remain bounded.

\textbf{Proposition 1 (Robustness of the Spatial Prototype).}
Consider the $l$-th model layer at communication round $t$. 
Let
$\mathcal{B}$ and $\mathcal{M}$ denote the benign and malicious client sets, respectively, with $|\mathcal{M}|<N/2$. 
For each parameter coordinate $q$, suppose that the benign gradients satisfy
\begin{equation}
    \left|
    g_{i,q}^{(l)} - m_q^{(l)}
    \right|
    \leq r_q^{(l)},
    \qquad
    \forall c_i\in\mathcal{B}
    \label{eq:benign_coordinate_bound}
\end{equation}
where $m_q^{(l)}$ denotes the center of the benign coordinate values and $r_q^{(l)}$ characterizes their natural variation. 
Let $\nu_q^{(l)}$ be the coordinate-wise median used by {\sysname}. 
Then,
\begin{equation}
    \left|
    \nu_q^{(l)} - m_q^{(l)}
    \right|
    \leq r_q^{(l)}.
    \label{eq:prototype_bound}
\end{equation}

\textit{Proof.}
Since fewer than half of the participating clients are malicious, more than half of the values at coordinate $q$ lie within
$[m_q^{(l)}-r_q^{(l)},\,m_q^{(l)}+r_q^{(l)}]$.
The median of all $N$ coordinate values must therefore remain inside this interval, regardless of the values submitted by malicious
clients. Hence,
$|\nu_q^{(l)}-m_q^{(l)}|\leq r_q^{(l)}$.
\hfill

Proposition 1 shows that the spatial prototype cannot be arbitrarily shifted by a minority of malicious clients. 
Therefore, the coordinate-wise median provides a stable reference for the subsequent Wasserstein-based distributional comparison, even when malicious updates contain large perturbations.

\textbf{Proposition 2 (Bounded Temporal Tracking Error).}
For a benign client $c_i$, assume that the change in its local gradient between two consecutive communication rounds is bounded as
\begin{equation}
    \left\|
    g_i^t-g_i^{t-1}
    \right\|_2
    \leq \rho_i,
    \label{eq:benign_temporal_drift}
\end{equation}
where $\rho_i$ denotes an upper bound on the variation induced by normal local optimization. 
Given the EMA estimator in Eq.~\eqref{eq:ema}, the temporal anomaly score
$\mathcal{S}_i^t=\|g_i^t-\hat{\boldsymbol{h}}_i^t\|_2$
satisfies
\begin{equation}
    \mathcal{S}_i^t
    \leq
    \beta^t \mathcal{S}_i^0
    +
    \frac{1-\beta^t}{1-\beta}\rho_i.
    \label{eq:temporal_bound}
\end{equation}

\textit{Proof.}
From Eq.~\eqref{eq:ema}, we have
\begin{align}
    g_i^t-\hat{\boldsymbol{h}}_i^t
    &=
    g_i^t-g_i^{t-1}
    +
    \beta
    \left(
    g_i^{t-1}-\hat{\boldsymbol{h}}_i^{t-1}
    \right).
\end{align}
Taking the $\ell_2$ norm and applying the triangle inequality gives
\begin{equation}
    \mathcal{S}_i^t
    \leq
    \rho_i
    +
    \beta\mathcal{S}_i^{t-1}.
\end{equation}
Applying this relation recursively yields
\begin{equation}
    \mathcal{S}_i^t
    \leq
    \beta^t\mathcal{S}_i^0
    +
    \rho_i
    \sum_{k=0}^{t-1}\beta^k
    =
    \beta^t\mathcal{S}_i^0
    +
    \frac{1-\beta^t}{1-\beta}\rho_i.
\end{equation}
\hfill$\square$

Proposition 2 provides an explicit upper bound on the temporal deviation of benign clients under bounded optimization drift. 
As $t$ increases, the effect of the initialization term decreases, and the temporal score satisfies
\begin{equation}
    \limsup_{t\rightarrow\infty}
    \mathcal{S}_i^t
    \leq
    \frac{\rho_i}{1-\beta}.
\end{equation}
Hence, the temporal deviation of a benign client remains bounded by its normal optimization variation and the EMA smoothing factor.

The above results characterize two sources of robustness in {\sysname}. 
Proposition 1 shows that the spatial prototype remains within the benign coordinate range under the benign-majority assumption, while Proposition 2 establishes an upper bound on the temporal deviation of benign clients under bounded optimization drift.

Based on the robust spatial reference, {\sysname} first identifies clients exhibiting statistically atypical distributional deviations relative to the current client population. 
The resulting suspicious set $\mathcal{C}_{sus}$ is then partitioned into candidate clusters $\{\mathcal{G}_1,\ldots,\mathcal{G}_K\}$, whose mean temporal anomaly scores $\bar{\mathcal{S}}_{\mathcal{G}_k}^t$ are compared against the data-driven tolerance boundary $\mathcal{S}_{tol}^t$.
Together, these results provide theoretical support for the spatio-temporal design of {\sysname} without assuming a predefined separation between benign and malicious gradients.

\section{Experiments}
We conduct extensive experiments to evaluate the effectiveness of {\sysname} under both IID and Non-IID settings.

\begin{table*}[t]
\centering

\definecolor{oursbg}{HTML}{FFF2CC}

\definecolor{headerbg}{HTML}{EBEBEB}

\definecolor{secondbest}{HTML}{1A5F7A} 

\newcommand{\sbest}[1]{\textcolor{secondbest}{\underline{#1}}}

\small 
\renewcommand{\arraystretch}{0.85} 
\setlength{\tabcolsep}{2.5pt}

\setlength{\aboverulesep}{0pt}
\setlength{\belowrulesep}{0pt}
\setlength{\extrarowheight}{1.5pt} 
\caption{Detection performance comparison across different datasets and attacks. \textbf{Bold} indicates best, and \sbest{colored underline} indicates second-best.}
\resizebox{\textwidth}{!}{
\begin{tabular}{c c l || c c | c c | c c | c c | c c | c c | >{\columncolor{oursbg}}c >{\columncolor{oursbg}}c}
\toprule

\rowcolor{headerbg}
 & & & \multicolumn{2}{c|}{\textbf{Mkrum}} & \multicolumn{2}{c|}{\textbf{DnC}} & \multicolumn{2}{c|}{\textbf{FLTRUST}} & \multicolumn{2}{c|}{\textbf{BOBA}} & \multicolumn{2}{c|}{\textbf{FLEDGE}} & \multicolumn{2}{c|}{\textbf{FLAME}} & \multicolumn{2}{c}{\cellcolor{oursbg}\textbf{Ours}} \\
\cmidrule(lr){4-5} \cmidrule(lr){6-7} \cmidrule(lr){8-9} \cmidrule(lr){10-11} \cmidrule(lr){12-13} \cmidrule(lr){14-15} \cmidrule(l){16-17}

\rowcolor{headerbg}
\multirow{-2}{*}{\textbf{Dataset}} & \multirow{-2}{*}{\textbf{Type}} & \multirow{-2}{*}{\textbf{Attack}} & $\mathcal{TPR}$ & $\mathcal{FPR}$ & $\mathcal{TPR}$ & $\mathcal{FPR}$ & $\mathcal{TPR}$ & $\mathcal{FPR}$ & $\mathcal{TPR}$ & $\mathcal{FPR}$ & $\mathcal{TPR}$ & $\mathcal{FPR}$ & $\mathcal{TPR}$ & $\mathcal{FPR}$ & \cellcolor{oursbg}$\mathcal{TPR}$ & \cellcolor{oursbg}$\mathcal{FPR}$ \\ 
\midrule

\multirow{7}{*}{CIFAR-10} 
 & \multirow{4}{*}{\shortstack{Non-\\Adaptive}} 
 & LIE & 11.90 & 52.03 & 7.55 & 35.61 & 53.08 & 34.53 & 0.00 & \sbest{25.00} & 0.00 & \sbest{25.00} & \textbf{92.18} & 30.57 & \sbest{91.36} & \textbf{6.93} \\
 & & Label-Flipping & 22.91 & 49.27 & 88.90 & 15.27 & 54.91 & 30.94 & \sbest{97.31} & \textbf{0.67} & 81.54 & 4.61 & 62.80 & 36.22 & \textbf{99.73} & \sbest{1.84} \\
 & & PoisonedFL & 12.94 & 51.76 & 0.00 & 55.00 & 14.93 & 21.27 & \textbf{97.96} & \textbf{0.51} & 5.29 & 23.68 & 0.00 & 55.00 & \sbest{94.47} & \sbest{6.31} \\
 & & FedGhost & 12.77 & 51.81 & \sbest{44.49} & \sbest{13.88} & 24.48 & 18.88 & 26.18 & 18.45 & 8.10 & 22.98 & 20.00 & 50.00 & \textbf{88.08} & \textbf{1.54} \\
\cmidrule(l){2-17} 
 & \multirow{3}{*}{Adaptive} 
 & Fang & 71.46 & 37.13 & 32.95 & 54.26 & \textbf{100.00} & 28.32 & 4.56 & \sbest{23.86} & 0.00 & 25.00 & 45.91 & 55.95 & \sbest{96.17} & \textbf{0.34} \\
 & & Min-Max & 54.23 & 41.44 & \textbf{100.00} & 12.50 & 42.60 & 26.27 & \textbf{100.00} & \textbf{0.00} & 48.05 & 12.99 & \sbest{99.17} & 26.73 & \sbest{99.17} & \sbest{2.85} \\
 & & Min-Sum & 0.00 & 55.00 & 0.00 & 37.50 & 42.93 & 48.99 & 0.00 & \sbest{25.00} & 0.00 & \sbest{25.00} & \sbest{87.02} & 31.60 & \textbf{99.00} & \textbf{0.37} \\
\midrule

\multirow{7}{*}{\shortstack{Fashion\\-MNIST} }
 & \multirow{4}{*}{\shortstack{Non-\\Adaptive}} 
 & LIE & 14.81 & 51.30 & 0.67 & 37.33 & 57.41 & \sbest{10.65} & 0.00 & 25.00 & 0.00 & 25.00 & \sbest{98.25} & 25.54 & \textbf{99.50} & \textbf{0.06} \\
 & & Label-Flipping & 98.11 & 30.47 & 93.12 & 14.22 & \textbf{99.98} & \textbf{0.13} & 97.11 & \sbest{0.72} & 95.92 & 1.02 & 74.81 & 30.31 & \sbest{99.35} & 2.84 \\
 & & PoisonedFL & 29.92 & 47.52 & \textbf{99.42} & 25.00 & 9.40 & 22.65 & 96.57 & \textbf{0.86} & 14.43 & 21.39 & \sbest{98.67} & 26.24 & 97.37 & \sbest{5.59} \\
 & & FedGhost & 56.64 & 40.84 & 28.18 & 17.95 & \sbest{66.17} & \sbest{8.46} & 8.01 & 23.11 & 0.30 & 24.93 & 57.71 & 33.38 & \textbf{87.79} & \textbf{2.52} \\
\cmidrule(l){2-17}
 & \multirow{3}{*}{Adaptive} 
 & Fang & 0.37 & 54.91 & 28.68 & 55.33 & \textbf{100.00} & \textbf{0.15} & 0.50 & 24.88 & 0.00 & 25.00 & 39.10 & 53.49 & \sbest{99.25} & \sbest{0.25} \\
 & & Min-Max & 51.42 & 42.14 & \sbest{99.80} & 12.51 & 22.64 & 19.34 & \textbf{100.00} & \textbf{0.00} & 60.13 & 10.29 & \textbf{100.00} & 27.45 & 99.75 & \sbest{0.19} \\
 & & Min-Sum & 0.00 & 54.99 & 0.00 & 37.50 & 1.99 & \sbest{24.50} & 0.00 & 25.00 & 0.00 & 25.00 & \sbest{53.12} & 37.18 & \textbf{99.75} & \textbf{0.28} \\
\midrule

\multirow{7}{*}{MNIST} 
 & \multirow{4}{*}{\shortstack{Non-\\Adaptive}} 
 & LIE & 6.83 & 53.29 & 0.45 & 37.39 & 0.00 & \sbest{25.00} & 0.00 & \sbest{25.00} & 0.00 & \sbest{25.00} & \textbf{99.75} & 27.02 & \sbest{99.00} & \textbf{2.27} \\
 & & Label-Flipping & 97.81 & 30.55 & 82.56 & 12.50 & 92.48 & 1.34 & \textbf{99.21} & \sbest{0.71} & \sbest{98.01} & \textbf{0.65} & 62.34 & 32.76 & 94.89 & 4.83 \\
 & & PoisonedFL & 47.75 & 43.06 & \textbf{99.67} & 12.58 & 25.62 & 18.59 & 86.62 & \textbf{3.35} & 10.35 & 22.41 & \sbest{99.58} & 21.18 & 97.67 & \sbest{7.07} \\
 & & FedGhost & 39.30 & 45.17 & 51.86 & \sbest{12.03} & 0.40 & 24.90 & 2.34 & 24.42 & 0.00 & 25.00 & \sbest{83.58} & 31.15 & \textbf{89.79} & \textbf{3.31} \\
\cmidrule(l){2-17}
 & \multirow{3}{*}{Adaptive} 
 & Fang & 1.62 & 54.59 & 46.28 & 50.93 & \textbf{100.00} & \textbf{0.00} & 1.74 & 24.56 & 0.00 & 25.00 & 38.58 & 53.51 & \sbest{98.50} & \sbest{0.22} \\
 & & Min-Max & 51.27 & 42.18 & \sbest{99.67} & 12.50 & 16.77 & 2.81 & \textbf{100.00} & \textbf{0.00} & 71.64 & 7.09 & \textbf{100.00} & 24.24 & 91.52 & \textbf{0.00} \\
 & & Min-Sum & 0.22 & 54.94 & 0.00 & 37.50 & 0.00 & \sbest{25.00} & 0.00 & \sbest{25.00} & 0.00 & \sbest{25.00} & \sbest{65.84} & 30.23 & \textbf{99.00} & \textbf{0.12} \\
\midrule

\multicolumn{3}{c||}{\textbf{Average}} & 32.49 & 46.88 & 47.82 & 28.54 & 44.09 & 18.70 & 43.72 & \sbest{14.10} & 23.51 & 19.14 & \sbest{70.40} & 35.23 & \textbf{96.24} & \textbf{2.37} \\
\bottomrule
\end{tabular}
}
\label{tab:all_attacks_categorized}

\end{table*}

\begin{figure*}[t] 
    \centering
    
    \begin{subfigure}{0.24\textwidth}
        \centering
        \includegraphics[width=\linewidth]{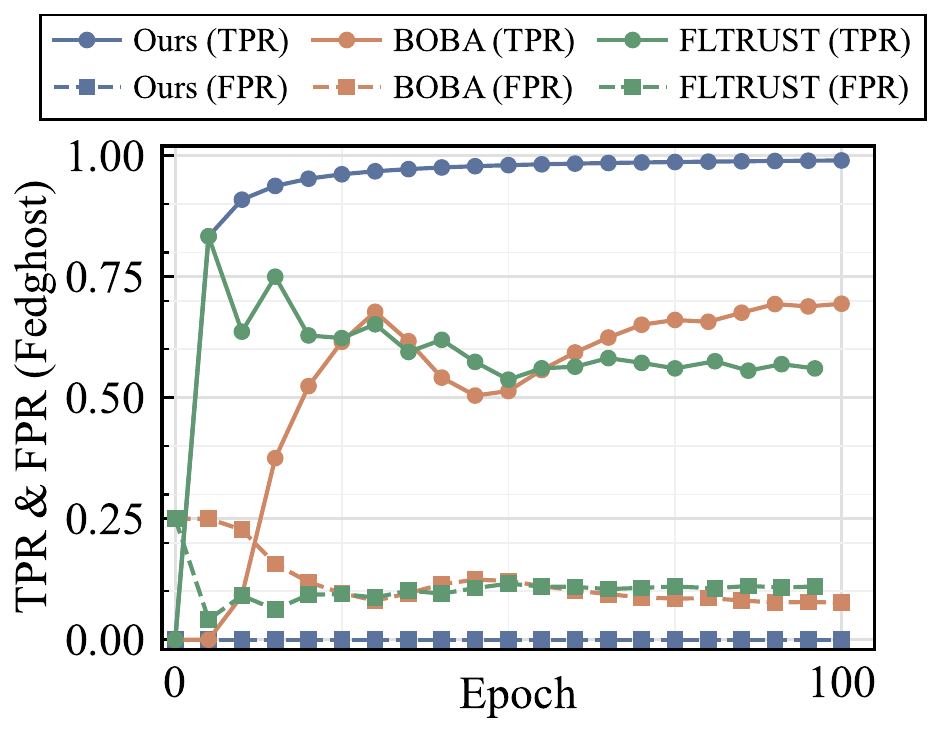}
        \label{fig:FedGhost}
    \end{subfigure}\hfill
    \begin{subfigure}{0.24\textwidth}
        \centering
        \includegraphics[width=\linewidth]{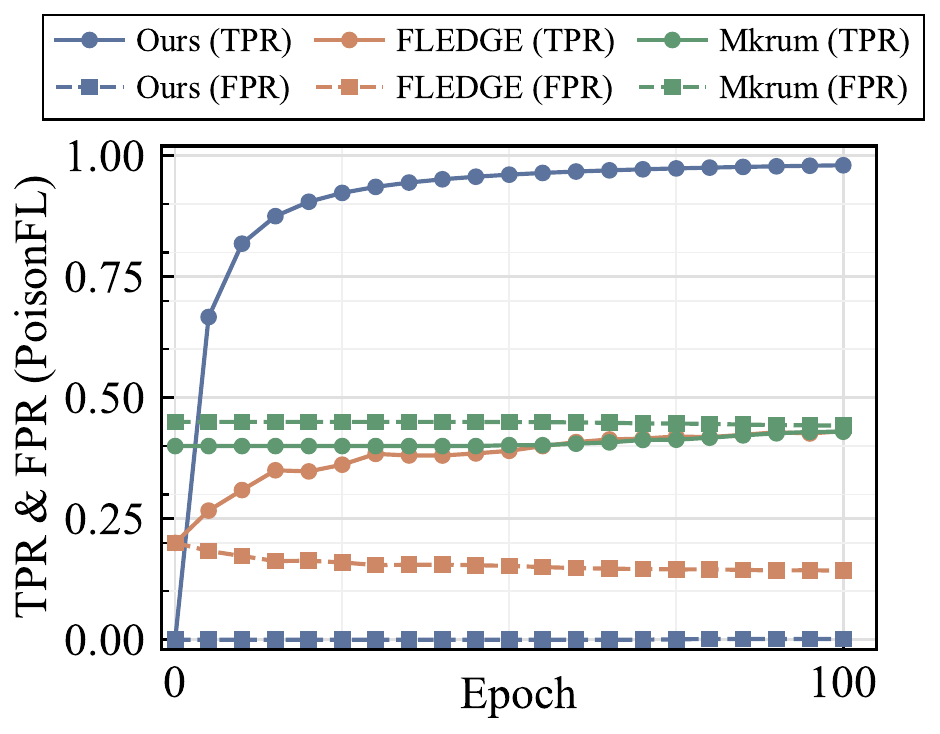}
        \label{fig:poisonfl}
    \end{subfigure}\hfill
    \begin{subfigure}{0.24\textwidth}
        \centering
        \includegraphics[width=\linewidth]{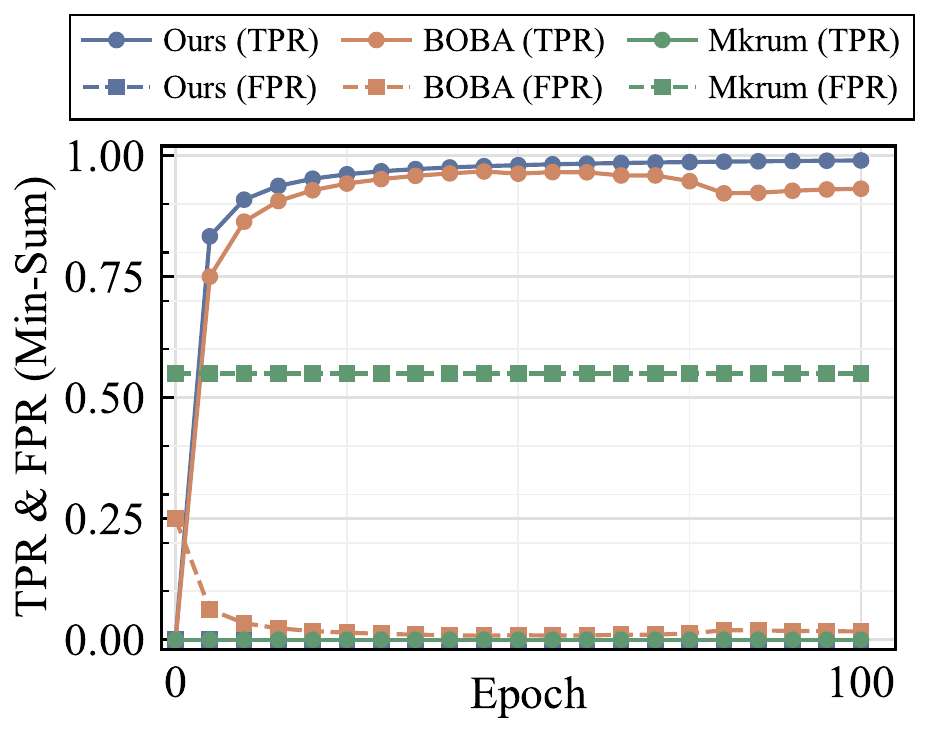}
        \label{fig:minsum}
    \end{subfigure}\hfill
    \begin{subfigure}{0.24\textwidth}
        \centering
        \includegraphics[width=\linewidth]{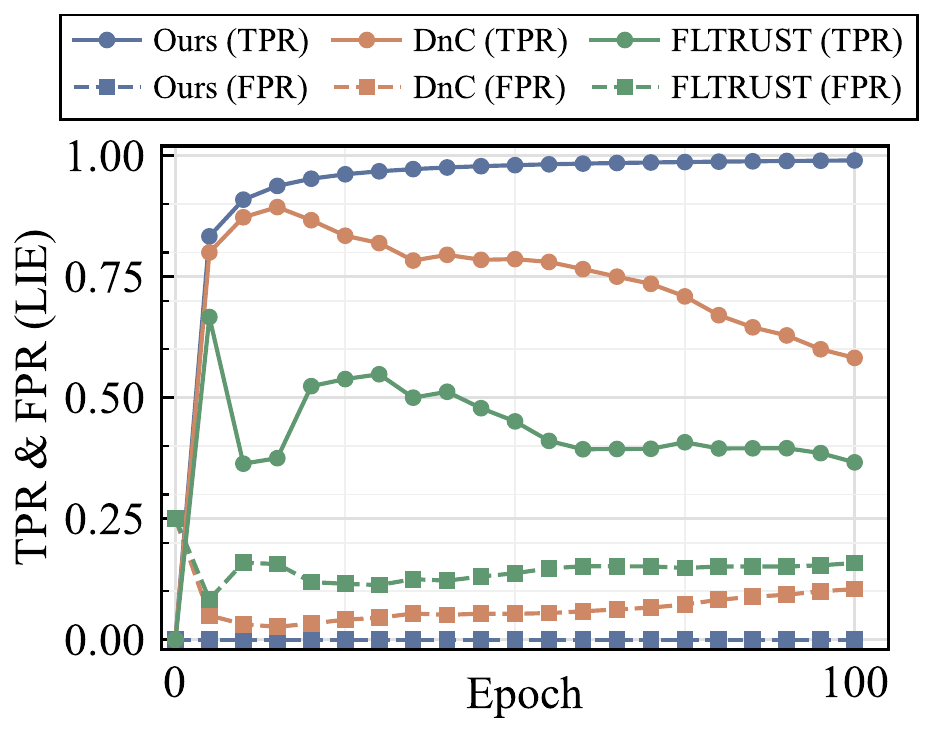}
        \label{fig:lie}
    \end{subfigure}
    
    \captionsetup{justification=centering}
    \caption{Evolution of detection performance over training epochs against various attacks on Tiny-ImageNet.}
    \label{fig:nattacker_tiny_all}
\end{figure*}

\subsection{Experimental Setup}

\noindent \textbf{Datasets and Models.}
We evaluate {\sysname} on four widely-used image classification datasets: {MNIST}, {Fashion-MNIST}, {CIFAR-10} and {Tiny-ImageNet}. For {Tiny-ImageNet}, we adopt ResNet18 as the backbone model. 
For CIFAR-10, we adopt AlexNet as the backbone model, while for MNIST and Fashion-MNIST we use MLPNet as the backbone.

\noindent \textbf{Experimental Setup.} We simulate an FL system with $N=50$ clients for 600 communication rounds, configuring a default malicious client ratio of 20\% that ranges from 10\% to 40\% in our extensive evaluations. 
For local training, clients allocate 20\% of their local samples for validation and optimize the model using stochastic gradient descent (SGD) with a batch size of 125. The initial learning rate is set to 0.5 for CIFAR-10 and Tiny-ImageNet while 0.1 for the other two datasets, combined with an exponential decay factor of 0.99 per round. To systematically evaluate the impact of data heterogeneity, we partition the datasets into both IID and Non-IID settings. 
The Non-IID partitions are synthesized using a Dirichlet distribution with a baseline concentration parameter of $d=0.5$.
We further vary $d \in \{0.1,0.3,0.5,0.7,0.9\}$ to evaluate different degrees of data heterogeneity, where a smaller $d$ corresponds to a more skewed client-wise data distribution and therefore stronger Non-IID heterogeneity.

\noindent \textbf{Attack and Defense Baselines.}
We evaluate {\sysname} against $7$ poisoning attacks, categorized by whether they dynamically optimize malicious updates according to the
training state or aggregation mechanism: \textit{adaptive attacks} (Fang~\cite{fang2020local}, Min-Max, and Min-Sum~\cite{shejwalkar2021manipulating}) and \textit{non-adaptive attacks} that rely on predefined statistics, fixed manipulation rules, or consistent attack strategies (LIE~\cite{baruch2019little}, PoisonedFL~\cite{11093946}, Label-Flipping~\cite{tolpegin2020data}, and FedGhost~\cite{ma2025FedGhost}).
For defenses, we compare against a diverse set of robust defense
baselines, including Mkrum~\cite{blanchard2017machine},
Bulyan~\cite{guerraoui2018hidden},
Tri-mean~\cite{yin2018byzantine},
DnC~\cite{shejwalkar2021manipulating},
FLAME~\cite{nguyen2022flame},
FLTrust~\cite{cao2020fltrust},
BOBA~\cite{bao2024boba}, and
FLEDGE~\cite{castillo2023fledge}.
In addition, we conduct a focused comparison with two recent methods,  FLGuardian~\cite{zhou2025flguardian} and FedAligns~\cite{qiu2026fedaligns}, to further assess the competitiveness of {\sysname} against recent update-analysis approaches.

\noindent \textbf{Evaluation Metrics.}
We evaluated the performance of {\sysname} using the following metrics: True Positive Rate, False Positive Rate, and Accuracy. 
TPR is the proportion of malicious clients correctly identified as malicious, and FPR is the proportion of benign clients incorrectly classified as malicious. 
Accuracy (Acc) refers to the global model's classification accuracy on the clean test set, measured as the fraction of correctly predicted test examples.

\subsection{Experimental Results}

\subsubsection{{\sysname} Outperforms State-of-the-Art Defenses}












We provide a comprehensive evaluation of {\sysname} by analyzing its impact on global model utility (Defense Effectiveness) and its precision in identifying malicious clients (Detection Performance).

\paragraph{\textbf{Comparison to State-of-the-Arts}} Table~\ref{tab:all_attacks_categorized} illustrates the detection performance across various datasets and attacks using TPR and FPR metrics. 
The results demonstrate {\sysname}'s superior performance across all threat scenarios, confirming its enhanced capability to accurately pinpoint malicious clients while protecting benign ones. 
Take the result of the Min-Sum attack on CIFAR-10 as an example: our method achieves an outstanding TPR of 99.00\% with FPR of 0.37\%. 
In contrast, the best counterpart in terms of TPR, FLAME, only reaches 87.02\% TPR while suffering from a high FPR of 31.60\%. 
Notably, conventional defensive methods consistently exhibit a severe trade-off between detection accuracy and false alarms, revealing their inability to perform effective malicious client discrimination. 
For instance, while methods like FLAME and DnC can occasionally achieve high TPR against specific attacks, they inherently incur unacceptable FPR, which would improperly penalize normal clients and degrade the global model. 
Overcoming these limitations, {\sysname} maintains a highly stable and precise detection capability. 
As shown in the overall average, {\sysname} decisively outperforms all baselines with an average TPR of 96.24\% and an exceptionally low FPR of 2.37\%, ensuring robust defense without sacrificing benign client contributions.

\paragraph{\textbf{Comparison with Recent Defenses}}
To further evaluate the competitiveness of {\sysname}, we compare it with two recent federated learning security methods, FLGuardian~\cite{zhou2025flguardian} and FedAligns~\cite{qiu2026fedaligns}, under six representative poisoning attacks. As shown in Table~\ref{tab:attack_robustness}, {\sysname}
achieves an average TPR of $94.71\%$ while maintaining an average FPR of only $3.06\%$. 
Although FLGuardian achieves slightly higher TPR under several attacks, its average FPR reaches $23.96\%$, indicating more frequent misclassification of benign clients. FedAligns reduces the average FPR to $10.36\%$, but its average TPR decreases to $73.98\%$. 
In comparison, {\sysname} maintains both high detection sensitivity and consistently low false-positive rates, demonstrating a more favorable balance between malicious-client detection and benign-client preservation across the evaluated attacks.

\begin{figure}[t]  
    \centering
    \includegraphics[width=0.45\textwidth]{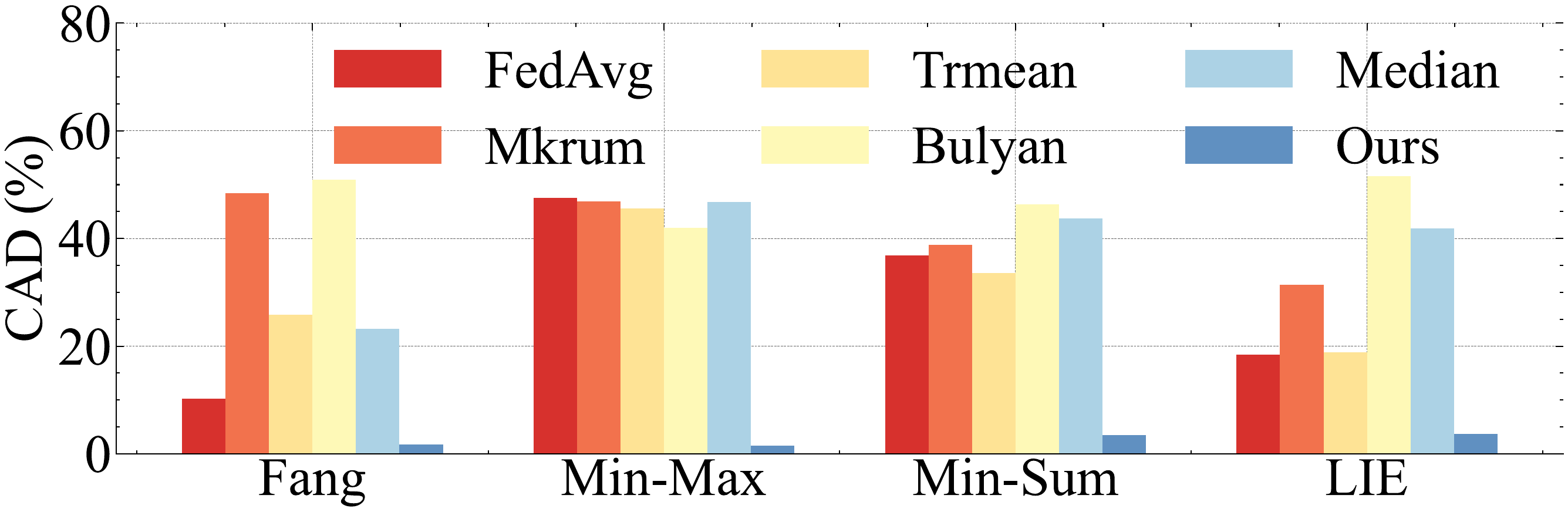}
    \caption{Clean Accuracy Drop (CAD) comparison of different defense methods on CIFAR-10 with AlexNet.}
    \label{fig:cad}
\end{figure}

As depicted in Fig.~\ref{fig:cad}, we further evaluate the Clean Accuracy Drop (CAD) under different attacks on CIFAR-10. 
{\sysname} maintains a low CAD across all evaluated settings, indicating limited degradation of clean-model utility after defense. 
In contrast, several baseline defenses exhibit substantially larger accuracy drops; for example, Bulyan and Mkrum incur CAD values exceeding $40\%$ under attacks such as Fang and Min-Max. These results suggest that reducing false positives helps preserve benign client updates and mitigates the degradation of clean-model performance during robust aggregation.

To further examine generalizability, we evaluate {\sysname} on the larger-scale Tiny-ImageNet dataset using a deeper ResNet18 architecture.
As shown in Table~\ref{tab:attacks_comparison} and Fig.~\ref{fig:nattacker_tiny_all}, {\sysname} maintains high TPR and low FPR across all evaluated attacks. 
Compared with the baseline methods, its detection performance remains stable under the larger dataset and deeper model setting. 
These results demonstrate the transferability of {\sysname} to a more challenging vision task and model architecture.

\begin{table}[t]
\centering

\setlength{\aboverulesep}{0pt}
\setlength{\belowrulesep}{0pt}

\renewcommand{\arraystretch}{1.2} 

\setlength{\tabcolsep}{1pt} 
\caption{Detection performance for Tiny-ImageNet with ResNet18.}

\resizebox{\columnwidth}{!}{

\begin{tabular}{@{} l | c c | c c | c c | c c | c c | c c @{}} 
\toprule[1.5pt]

\multirow{2}{*}{\textbf{Attack}} & \multicolumn{2}{c|}{\textbf{Mkrum}} & \multicolumn{2}{c|}{\textbf{DnC}} & \multicolumn{2}{c|}{\textbf{FLTrust}} & \multicolumn{2}{c|}{\textbf{BOBA}} & \multicolumn{2}{c|}{\textbf{FLEDGE}} & \multicolumn{2}{c}{\textbf{Ours}} \\
\cmidrule(l){2-13}

& TPR & FPR & TPR & FPR & TPR & FPR & TPR & FPR & TPR & FPR & TPR & FPR \\ 
\midrule[1pt] 

\textbf{LIE}      & 0.00  & 55.00 & 59.21 & 10.20 & 37.62 & 15.59 & \textbf{99.11} & \underline{1.22} & 0.00  & 25.00 & \underline{99.01} & \textbf{0.00} \\
\midrule 

\textbf{Min-Max}  & 27.03 & 48.24 & 97.92 & \underline{0.52}  & 56.93 & 10.77 & \textbf{100.00}& \textbf{0.00} & 4.06  & 23.99 & \underline{98.02} & \textbf{0.00} \\
\midrule

\textbf{Min-Sum}  & 0.00  & 55.00 & 61.39 & 9.65  & 52.97 & 11.76 & \underline{94.65}  & \underline{1.34} & 0.00  & 25.00 & \textbf{99.01} & \textbf{0.00} \\
\midrule

\textbf{PoisonedFL} & 42.97 & 44.26 & \underline{98.71} & 0.32  & 30.10 & 17.48 & \textbf{100.00}& \textbf{0.00} & 43.07 & 14.23 & 98.02 & \underline{0.12} \\
\midrule

\textbf{FedGhost} & 28.81 & 47.80 & 50.79 & 12.30 & 54.80 & 11.30 & \underline{69.41}  & \underline{7.65} & 20.10 & 19.98 & \textbf{99.01} & \textbf{0.00} \\
\bottomrule[1.5pt] 
\end{tabular}
} 
\label{tab:attacks_comparison}
\end{table}

\subsubsection{Robustness Evaluation of \sysname}

\begin{figure}[t]
    \centering
    \begin{subfigure}{\linewidth}
        \centering
        
        \includegraphics[width=1.0\linewidth]{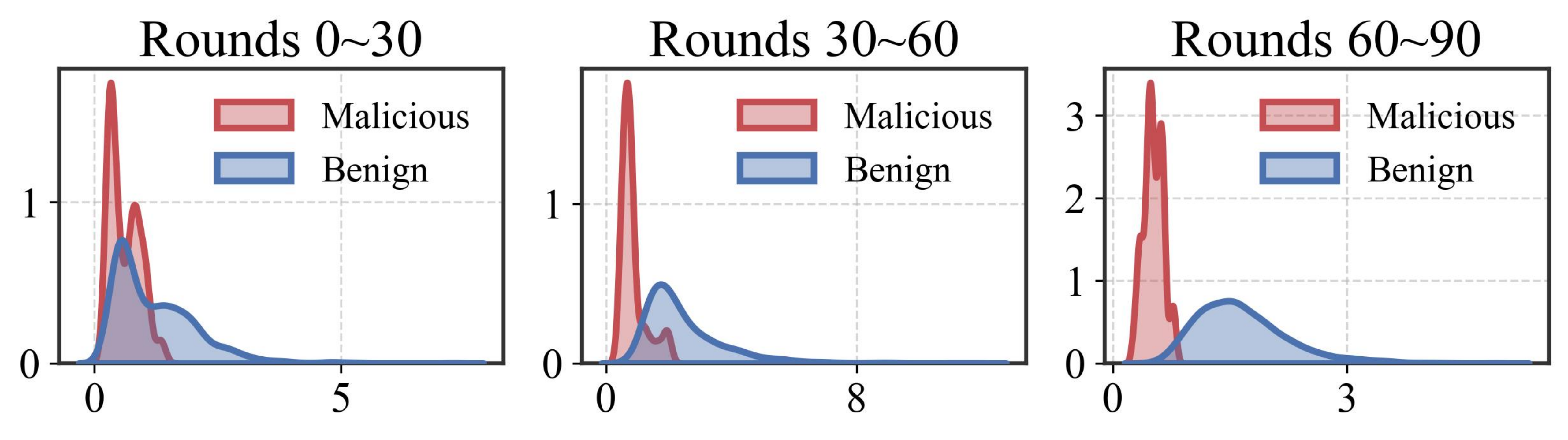}
        
        \caption{Deviation distributions under Euclidean distance}
        
        \label{fig:density_a}
    \end{subfigure}

    \begin{subfigure}{\linewidth}
        \centering
        \includegraphics[width=1.0\linewidth]{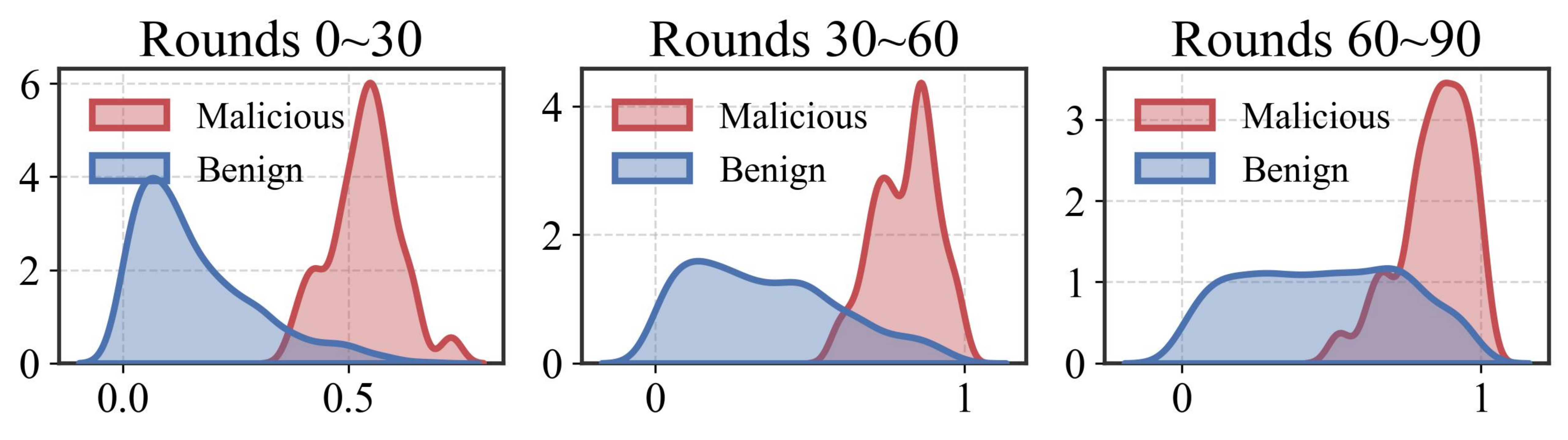}
        \caption{Deviation distributions under Cosine similarity}
        \label{fig:density_b}
    \end{subfigure}

    \begin{subfigure}{\linewidth}
        \centering
        \includegraphics[width=1.0\linewidth]{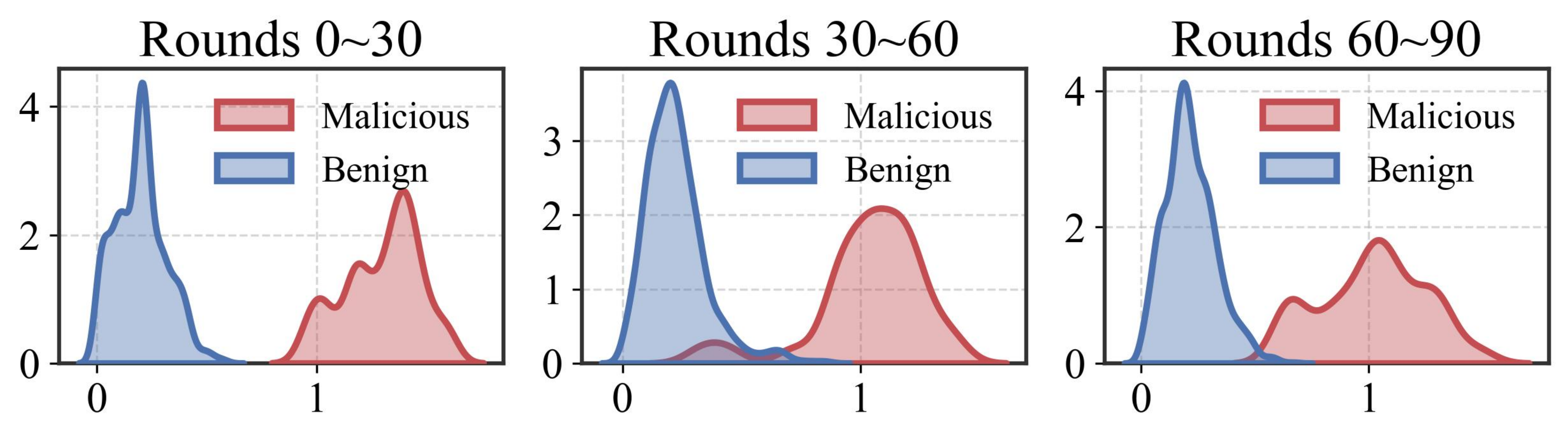}
        \caption{Deviation distributions under Wasserstein distance}
        \label{fig:density_c}
    \end{subfigure}
    \caption{Visualization of gradient distance distributions under different metrics and training phases.}
    \label{fig:all_densities}
\end{figure}

\paragraph{\textbf{Impact of Wasserstein Distance-based Distributional Alignment}}
To evaluate the distinguishability of different distance metrics, we compute the deviation of each client's gradient from the global median at every round and visualize their probability densities using Kernel Density Estimation (KDE). 
Using the Min-Sum attack on CIFAR-10 as a representative case, Fig.~\ref{fig:all_densities} contrasts these deviation distributions between benign and malicious clients across different training phases.
Traditional Euclidean and cosine distances (Figs.~\ref{fig:all_densities}(a) and ~\ref{fig:all_densities}(b)) fail to maintain a clear decision boundary. 
As training progresses, data heterogeneity disperses the benign gradient space, allowing adaptive attacks to perfectly camouflage their point-wise deviations. 
In contrast, under {\sysname} (Fig.~\ref{fig:all_densities}(c)), the distributions of benign and malicious clients remain strictly separated throughout all phases. 
This is because our Wasserstein-based alignment evaluates the optimal transport cost between entire probability distributions, capturing higher-order structural shifts rather than easily spoofed point-wise distances. 
Overall, the experiment demonstrates that while Non-IID heterogeneity severely degrades the distinguishability of traditional geometric metrics, {\sysname} proves highly effective and robust in exposing stealthy adaptive perturbations.

\begin{table}[t]
\centering
\caption{Detection performance comparison with recent defense methods
under representative poisoning attacks (\%).}
\label{tab:attack_robustness}

\small
\setlength{\tabcolsep}{2.5pt}
\renewcommand{\arraystretch}{0.45}

\resizebox{\columnwidth}{!}{
\begin{tabular}{l|cc|cc|cc}
\toprule
\multirow{2}{*}{\textbf{Attack}}
& \multicolumn{2}{c|}{\textbf{FLGuardian}}
& \multicolumn{2}{c|}{\textbf{FedAligns}}
& \multicolumn{2}{c}{\textbf{\sysname}} \\
\cmidrule(lr){2-3}
\cmidrule(lr){4-5}
\cmidrule(l){6-7}
& TPR$\uparrow$ & FPR$\downarrow$
& TPR$\uparrow$ & FPR$\downarrow$
& TPR$\uparrow$ & FPR$\downarrow$ \\
\midrule

Fang
& \textbf{98.71} & 1.19
& 62.59 & 11.65
& 96.17 & \textbf{0.34} \\

Min-Max
& 98.50 & 15.34
& 90.77 & 9.35
& \textbf{99.17} & \textbf{2.85} \\

Min-Sum
& 88.50 & 41.87
& 91.52 & 7.26
& \textbf{99.00} & \textbf{0.37} \\

LIE
& \textbf{94.61} & 14.02
& 81.80 & 8.58
& 91.36 & \textbf{6.93} \\

PoisonedFL
& \textbf{98.25} & 10.60
& 96.26 & 10.35
& 94.47 & \textbf{6.31} \\

FedGhost
& 87.41 & 60.71
& 20.95 & 14.96
& \textbf{88.08} & \textbf{1.54} \\

\midrule
\textbf{Average}
& 94.33 & 23.96
& 73.98 & 10.36
& \textbf{94.71} & \textbf{3.06} \\

\bottomrule
\end{tabular}
}
\end{table}

\begin{table}[t]
\centering

\definecolor{oursbg}{HTML}{FFF2CC}
\definecolor{headerbg}{HTML}{EBEBEB}
\definecolor{secondbest}{HTML}{1A5F7A}

\newcommand{\sbest}[1]{%
    \textcolor{secondbest}{\underline{#1}}%
}

\small
\renewcommand{\arraystretch}{0.8}
\setlength{\tabcolsep}{1.5pt}

\setlength{\aboverulesep}{0pt}
\setlength{\belowrulesep}{0pt}
\setlength{\extrarowheight}{1.5pt}

\caption{Detection performance comparison across varying Non-IID
degrees ($d$) on the MNIST dataset. \textbf{Bold} indicates best,
and \sbest{colored underline} indicates second-best.}
\label{tab:noniid}

\resizebox{\columnwidth}{!}{%
\begin{tabular}{
@{}l c ||
c c |
c c |
c c |
>{\columncolor{oursbg}}c
>{\columncolor{oursbg}}c@{}
}

\toprule

\rowcolor{headerbg}
& &
\multicolumn{2}{c|}{\textbf{Mkrum}} &
\multicolumn{2}{c|}{\textbf{DnC}} &
\multicolumn{2}{c|}{\textbf{FLAME}} &
\multicolumn{2}{c}{\cellcolor{oursbg}\textbf{Ours}}
\\

\cmidrule(lr){3-4}
\cmidrule(lr){5-6}
\cmidrule(lr){7-8}
\cmidrule(l){9-10}

\rowcolor{headerbg}
\multirow{-2}{*}{\textbf{Attack}} &
\multirow{-2}{*}{\textbf{$d$}} &
$\mathcal{TPR}$ & $\mathcal{FPR}$ &
$\mathcal{TPR}$ & $\mathcal{FPR}$ &
$\mathcal{TPR}$ & $\mathcal{FPR}$ &
\cellcolor{oursbg}$\mathcal{TPR}$ &
\cellcolor{oursbg}$\mathcal{FPR}$
\\

\midrule

\multirow{5}{*}{LIE}
& 0.1
& 6.45 & 53.39
& 19.01 & 32.75
& \textbf{99.67} & \sbest{23.39}
& \sbest{98.01} & \textbf{7.28}
\\

& 0.3
& 14.38 & 51.40
& 4.05 & 36.49
& \textbf{99.83} & \sbest{23.27}
& \sbest{95.87} & \textbf{1.10}
\\

& 0.5
& 15.54 & 51.12
& 4.05 & 36.49
& \textbf{99.50} & \sbest{25.54}
& \sbest{95.04} & \textbf{0.10}
\\

& 0.7
& 15.95 & 51.01
& 2.48 & 36.88
& \textbf{99.50} & \sbest{26.58}
& \sbest{95.87} & \textbf{0.41}
\\

& 0.9
& 11.07 & 52.23
& 0.99 & 37.25
& \textbf{99.33} & \sbest{30.08}
& \sbest{95.77} & \textbf{0.54}
\\

\midrule

\multirow{5}{*}{Fang}
& 0.1
& 4.55 & 53.86
& 2.81 & \sbest{36.80}
& \sbest{45.27} & 52.09
& \textbf{94.29} & \textbf{14.75}
\\

& 0.3
& 0.00 & 55.00
& 3.14 & \sbest{36.71}
& \sbest{38.79} & 52.05
& \textbf{97.00} & \textbf{0.19}
\\

& 0.5
& 0.00 & 55.00
& 0.25 & \sbest{37.44}
& \sbest{40.02} & 51.96
& \textbf{96.28} & \textbf{0.04}
\\

& 0.7
& 0.58 & 54.86
& 3.39 & \sbest{36.65}
& \sbest{40.98} & 56.99
& \textbf{95.53} & \textbf{0.00}
\\

& 0.9
& 0.25 & 54.94
& 3.31 & \sbest{36.67}
& \sbest{40.38} & 55.44
& \textbf{96.28} & \textbf{0.00}
\\

\midrule

\multirow{5}{*}{\shortstack{Min-\\Sum}}
& 0.1
& 0.00 & 55.00
& 0.08 & 37.48
& \sbest{85.52} & \sbest{31.76}
& \textbf{96.00} & \textbf{5.00}
\\

& 0.3
& 0.00 & 55.00
& 0.00 & 37.50
& \sbest{86.19} & \sbest{25.01}
& \textbf{96.69} & \textbf{5.06}
\\

& 0.5
& 0.00 & 55.00
& 0.00 & 37.50
& \sbest{79.37} & \sbest{30.94}
& \textbf{96.28} & \textbf{6.30}
\\

& 0.7
& 0.00 & 55.00
& 0.00 & 37.50
& \sbest{72.21} & \sbest{33.27}
& \textbf{97.52} & \textbf{6.57}
\\

& 0.9
& 0.00 & 55.00
& 0.00 & 37.50
& \sbest{84.86} & \sbest{30.83}
& \textbf{96.28} & \textbf{0.12}
\\

\midrule

\multirow{5}{*}{\shortstack{Min-\\Max}}
& 0.1
& 60.50 & 39.88
& \textbf{100.00} & \sbest{12.50}
& \textbf{100.00} & 27.27
& \sbest{97.52} & \textbf{0.21}
\\

& 0.3
& 68.10 & 37.98
& \textbf{100.00} & \sbest{12.50}
& \sbest{99.17} & 26.57
& 97.52 & \textbf{4.71}
\\

& 0.5
& 67.85 & 38.04
& \textbf{100.00} & \sbest{12.50}
& \textbf{100.00} & 26.12
& \sbest{97.52} & \textbf{0.00}
\\

& 0.7
& 71.82 & 37.05
& \textbf{100.00} & \sbest{12.50}
& \textbf{100.00} & 27.12
& \sbest{96.52} & \textbf{0.00}
\\

& 0.9
& 64.05 & 38.99
& \textbf{100.00} & \sbest{12.50}
& \textbf{100.00} & 29.98
& \sbest{97.27} & \textbf{0.00}
\\

\midrule

\multicolumn{2}{l||}{\textbf{Average}}
& 20.05 & 49.99
& 27.18 & \sbest{30.71}
& \sbest{80.53} & 34.31
& \textbf{96.45} & \textbf{2.62}
\\

\bottomrule

\end{tabular}%
}

\end{table}

\begin{figure}[t]  
    \centering
    \includegraphics[width=0.5\textwidth]{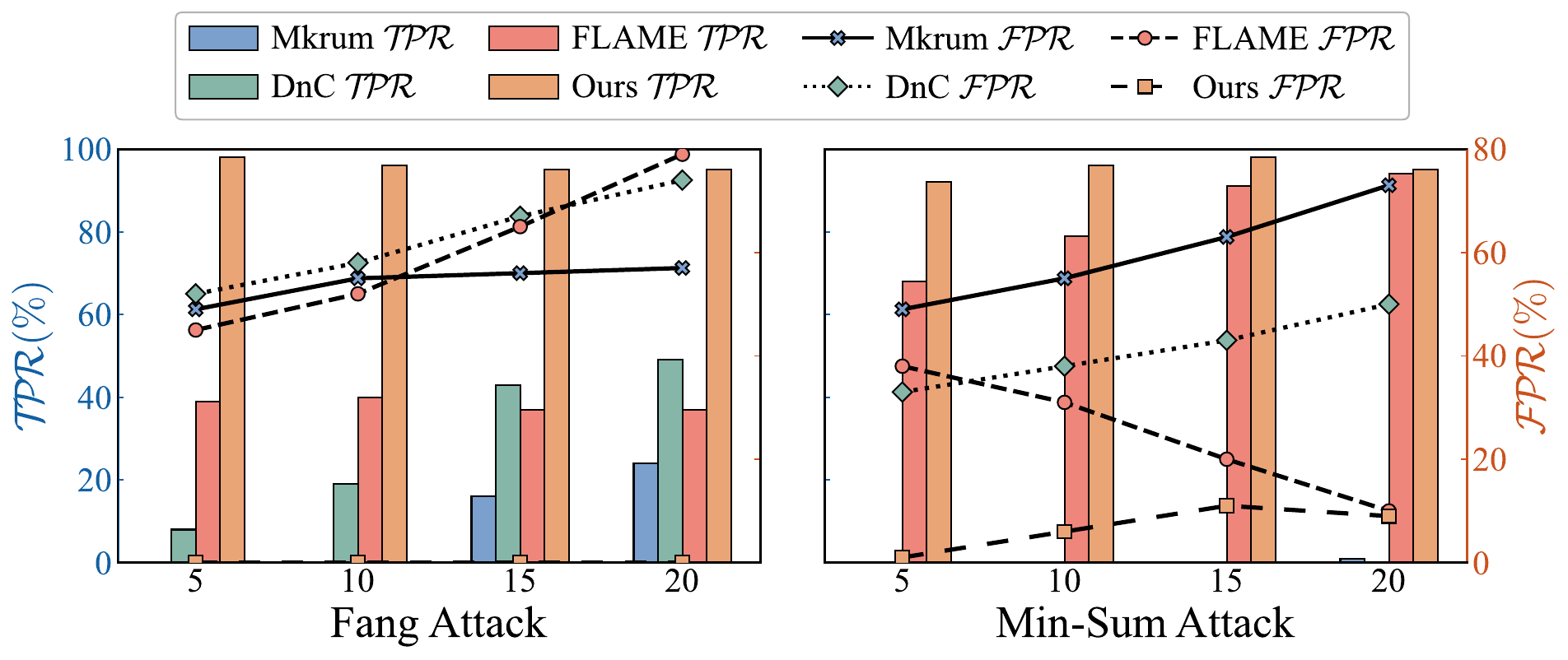}
    \caption{Detection performance under varying adversary scales on the MNIST dataset.}
    \label{fig:nattacker_MNIST}
\end{figure}

\begin{figure}[h]  
    \centering
    \includegraphics[width=0.5\textwidth]{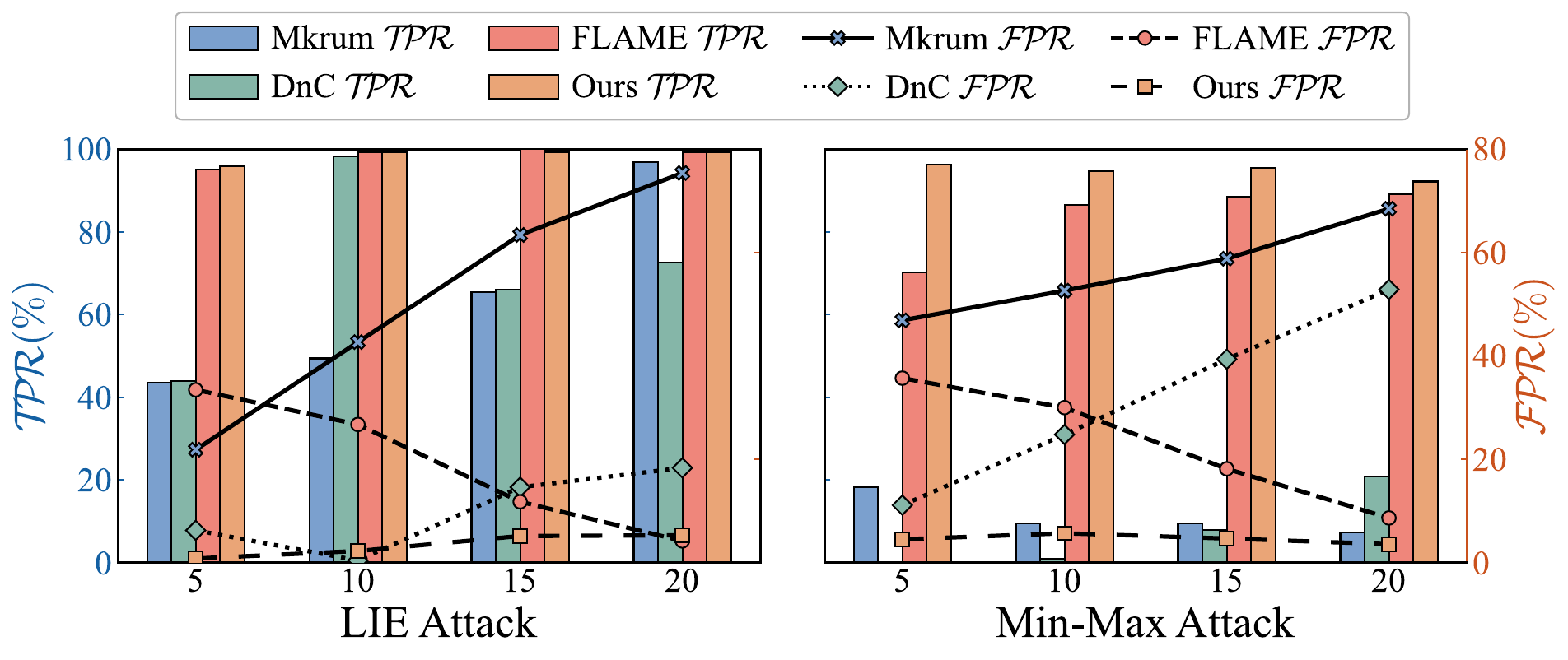}
    \caption{Detection performance under varying adversary scales on the CIFAR-10 dataset.}
    \label{fig:nattacker_Cifar}
\end{figure}

\paragraph{\textbf{Impact of Varying Non-IID degrees on the defense performance of {\sysname}}}
To evaluate robustness against varying statistical heterogeneity, we vary the Dirichlet concentration parameter
$d \in \{0.1,0.3,0.5,0.7,0.9\}$, where smaller values correspond to stronger Non-IID heterogeneity. As shown in Table \ref{tab:noniid}, {\sysname} maintains stable detection performance across all evaluated settings.
Even under the most heterogeneous setting ($d=0.1$), {\sysname} achieves an average TPR of $96.46\%$ across the four attacks, while maintaining an average FPR of $6.81\%$.

Across all Non-IID degrees and attacks, {\sysname} achieves an overall average TPR of $96.45\%$ and FPR of $2.62\%$. 
Although stronger heterogeneity increases the variation among benign clients and may therefore increase false positives, the detection sensitivity of
{\sysname} remains consistently high. 
In contrast, conventional geometric defenses exhibit substantially larger performance degradation under heterogeneous client distributions.

\paragraph{\textbf{Impact of Percentage of Malicious Client}} 
To evaluate the scalability of \sysname{} against varying adversarial capacities, we vary the malicious client ratio from 10\% to 40\% (corresponding to $n_{attacker} \in \{5, 10, 15, 20\}$ out of 50 total clients). 
As illustrated in Fig.~\ref{fig:nattacker_MNIST} and Fig.~\ref{fig:nattacker_Cifar} across both MNIST and CIFAR-10 datasets, an increasing $n_{attacker}$ significantly degrades the detection performance of baseline defenses. 
Under a low adversarial setting ($n_{attacker} = 5$), most methods establish a functional baseline for identifying malicious gradients. 
However, as the adversary scale expands to $n_{attacker} = 20$, baseline methods such as Mkrum and DnC experience a sharp increase in FPR alongside noticeable TPR fluctuations. 
FLAME similarly shows a degraded TPR, particularly under the Fang attack. 
In contrast, \sysname{} consistently isolates threats regardless of the attack scale. 
Even at a 40\% malicious ratio, it maintains a near-perfect TPR and a strictly minimal FPR across all evaluated attack types (Fang, Min-Sum, Min-Max, and LIE). 
These findings confirm that while larger adversarial collusions severely compromise existing defenses, \sysname{} exhibits robust adaptability and stability in highly corrupted federated environments.

\paragraph{\textbf{Hyperparameter Analysis}}
We analyze the sensitivity of {\sysname} to three key configurations, including the spatial screening coefficient $\alpha$, the EMA smoothing factor $\beta$, and the layer selection strategy.

\begin{figure}[t]  
    \centering
    \includegraphics[width=0.35\textwidth]{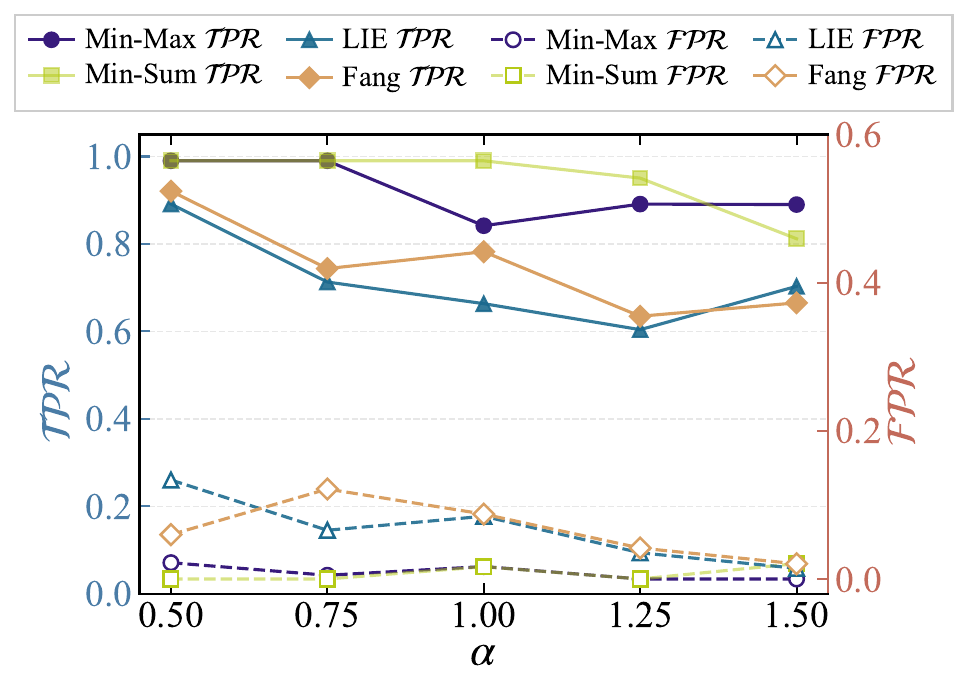}
    \caption{Sensitivity of {\sysname} to the spatial screening coefficient $\alpha$ under different poisoning attacks.}
    \label{fig:alpha}
\end{figure}

\textit{Impact of $\alpha$.}
The coefficient $\alpha$ controls the width of the population-adaptive spatial screening interval and therefore determines the trade-off between screening sensitivity and benign-client preservation. 
We vary $\alpha$ from $0.5$ to $1.5$, and the results are shown in Fig.~\ref{fig:alpha}.
A smaller $\alpha$ yields a tighter screening interval and flags more structurally atypical clients, whereas a larger $\alpha$ relaxes the screening criterion and consistently reduces the FPR.

For Min-Max and Min-Sum, {\sysname} maintains a TPR above $90\%$ over a wide range of $\alpha$, indicating limited sensitivity to the screening setting. 
In contrast, Fang and LIE are more sensitive because their poisoned updates more closely resemble benign variations.
A tighter screening interval, e.g., $\alpha \leq 0.75$, is therefore more effective against these stealthy attacks, achieving a TPR of $92.08\%$
against Fang while maintaining a low FPR. 
Overall, $\alpha$ provides a controllable trade-off between spatial screening sensitivity and false alarms.

\textit{Impact of $\beta$.}
The EMA factor $\beta$ controls the temporal memory of client behavior. 
A larger $\beta$ places more emphasis on historical updates and suppresses short-term fluctuations, whereas a smaller value makes the estimated trajectory more responsive to recent changes. 
As reported in Table~\ref{tab:ablation_layer_beta}, larger values of $\beta$ generally lead to better detection performance. For example, when the last two layers are used, increasing $\beta$ from $0.6$ to $0.9$ improves the TPR from $58.82\%$ to $86.96\%$, while reducing the FPR from $3.68\%$ to $1.09\%$. 
A similar trend is observed with shallow layers. 
Although the all-layer setting is not strictly monotonic, its best result is also obtained at $\beta=0.9$. 
This suggests that retaining sufficient historical information provides a more stable reference for temporal behavior modeling. Accordingly, we set $\beta=0.9$ by default.

\textit{Impact of Layer Selection.}
Table~\ref{tab:ablation_layer_beta} also evaluates the effect of different layer selections. Using the last two layers consistently achieves the highest or near-highest TPR across all EMA settings. 
At $\beta=0.9$, the last-two-layer configuration achieves the best overall performance with $86.96\%$ TPR and $1.09\%$ FPR, compared with $80.39\%/1.08\%$ using all layers and $86.27\%/1.64\%$ using shallow layers. 
The advantage is more evident for smaller $\beta$, where the last two layers provide substantially higher TPR than the all-layer setting. 
This result indicates that deeper layers provide more discriminative update information for poisoning detection, whereas including all layers may introduce additional variation from lower-level representations. 
Therefore, {\sysname} uses the last two layers in the default configuration.

For HDBSCAN, we use the pairwise cosine-distance matrix of suspicious client gradients and set \texttt{min\_cluster\_size=3}. 
HDBSCAN does not require a predefined number of clusters and can adapt to varying client densities, while isolated Non-IID updates can be treated as noise rather than being forcibly assigned to a cluster. 
This configuration is kept fixed throughout all experiments.

\begin{table}[t]
\centering
\caption{Ablation study of layer selection and EMA smoothing factor $\beta$ (\%).}
\label{tab:ablation_layer_beta}
\resizebox{\columnwidth}{!}{
\begin{tabular}{lcccccccc}
\toprule
\multirow{2}{*}{\textbf{Layer Selection}}
& \multicolumn{2}{c}{$\boldsymbol{\beta=0.6}$}
& \multicolumn{2}{c}{$\boldsymbol{\beta=0.7}$}
& \multicolumn{2}{c}{$\boldsymbol{\beta=0.8}$}
& \multicolumn{2}{c}{$\boldsymbol{\beta=0.9}$} \\
\cmidrule(lr){2-3}
\cmidrule(lr){4-5}
\cmidrule(lr){6-7}
\cmidrule(lr){8-9}
& TPR$\uparrow$ & FPR$\downarrow$
& TPR$\uparrow$ & FPR$\downarrow$
& TPR$\uparrow$ & FPR$\downarrow$
& TPR$\uparrow$ & FPR$\downarrow$ \\
\midrule

All Layers
& 43.14 & 4.61
& 37.25 & 5.59
& 54.90 & \textbf{1.18}
& 80.39 & \textbf{1.08} \\

Shallow Layers
& 47.06 & 4.85
& 58.82 & 3.47
& 69.18 & 2.87
& 86.27 & 1.64 \\

Last Two Layers
& \textbf{58.82} & \textbf{3.68}
& \textbf{70.83} & \textbf{2.99}
& \textbf{79.55} & 2.73
& \textbf{86.96} & 1.09 \\

\bottomrule
\end{tabular}}
\end{table}

\subsubsection{Computational Efficiency}
We further evaluate the server-side computational overhead of {\sysname} on Tiny-ImageNet with ResNet-18.
To reduce practical runtime, {\sysname} incorporates several implementation-level optimizations.

First, the Wasserstein distance is computed using the Sinkhorn approximation rather than solving the exact optimal transport problem.
Second, only the selected deep layers are involved in the distributional comparison, avoiding unnecessary computation over the entire model. 
Third, the client-wise Wasserstein evaluations and EMA-based temporal updates can be parallelized across clients.
Finally, the clustering stages operate separately on the screened benign and suspicious subsets, avoiding a monolithic clustering procedure over all clients.

As shown in Table~\ref{tab:runtime_overhead}, {\sysname} maintains moderate server-side runtime as the number of participating clients
increases. 
Specifically, the runtime increases from 1.0846~s at $N=50$ to 6.6254~s at $N=200$. Although lightweight methods such as FLTrust and DnC remain faster, {\sysname} incurs substantially lower runtime than more computationally intensive baselines such as MKrum and FLAME, demonstrating favorable practical scalability over the evaluated client scales.

\begin{table}[h]
\centering
\caption{\footnotesize Server-side runtime (s/round) on Tiny-ImageNet with ResNet-18 under varying client scales.}
\label{tab:runtime_overhead}
\resizebox{\linewidth}{!}{
\begin{tabular}{l|ccc}  
\toprule
\textbf{Defense Method}
& $\boldsymbol{N=50}$
& $\boldsymbol{N=100}$
& $\boldsymbol{N=200}$ \\
\midrule
Mkrum  & 6.8813 & 57.8227 & 441.8127 \\
FLAME  & 1.3086 & 5.1419  & 20.7491  \\
FLTrust& 0.2476 & 0.3613  & 0.5702   \\
DnC    & 0.3209 & 0.3849  & 0.4461   \\
\rowcolor{gray!15}
\textbf{{\sysname} (Ours)} & 1.0846 & 2.1975 & 6.6254 \\
\bottomrule
\end{tabular}
}
\end{table}

\section{Discussion and Limitations}

Although {\sysname} distinguishes poisoning-induced deviations from natural Non-IID variations through complementary spatial and temporal information, it has several limitations. First, robust prototype construction assumes a benign-client majority, and its reliability may degrade when malicious clients account for half or more of the participants. Second, temporal modeling requires sufficient client history, limiting its effectiveness in early training stages or under sporadic participation. Third, stronger adaptive attacks that jointly minimize distributional and temporal deviations may reduce detection effectiveness. Finally, layer-wise Wasserstein analysis and density-based clustering introduce additional server-side overhead. Future work will address higher malicious-client ratios, incomplete client histories, stronger adaptive attacks, and computational scalability.

\section{Conclusion}
We proposed {\sysname}, a defense for Non-IID FL poisoning attacks that overcomes the limitation of distribution-difference-based defenses by jointly modeling gradient spatial distributions and temporal evolution.
Through Wasserstein distance-based alignment and adaptive discriminative gap amplification, {\sysname} robustly distinguishes malicious perturbations from benign heterogeneity.
Experiments on standard benchmarks show that \sysname{} achieves an average TPR of 96.24\% and an average FPR of 2.37\%, outperforming state-of-the-art defenses under diverse adaptive attacks.

\section{Acknowledgment}
This work was supported by the National Natural Science Foundation of China (U23A20307, 62302361, U25A20429, 62501444, U23A20306, and 62436002), the Innovation Capability Support Program of Shaanxi Province (No.2025RS-CXTD-010), the Fundamental Research Funds for the Central Universities (QTZX26096 and QTZX26155), the China Postdoctoral Science Foundation (2023M732735 and 2024T170697), and the “111 Center” (B16037).

\bibliographystyle{IEEEtran}
\bibliography{references}

\end{document}